\documentclass[conference]{IEEEtran}
\IEEEoverridecommandlockouts
\usepackage{cite}
\usepackage{amsmath,amssymb,amsfonts}
\usepackage{graphicx}
\usepackage{textcomp}
\usepackage{mathrsfs}
\usepackage{bm}
\usepackage{amsmath,amssymb}
\usepackage[ruled,vlined]{algorithm2e}
\usepackage{subfig}
\usepackage{xcolor}
\usepackage{booktabs}
\allowdisplaybreaks[4]
\usepackage{setspace}
\def\BibTeX{{\rm B\kern-.05em{\sc i\kern-.025em b}\kern-.08em
    T\kern-.1667em\lower.7ex\hbox{E}\kern-.125emX}}
\begin{document}

\title{World Model Planning for Autonomous Mobile Energy Storage in Distribution Network Restoration}

\author{
\IEEEauthorblockN{
Taoyuan Yu\IEEEauthorrefmark{1},
Kui Wang\IEEEauthorrefmark{1},
Jian Zhong\IEEEauthorrefmark{2},
Zongdian Li\IEEEauthorrefmark{3},
Tao Yu\IEEEauthorrefmark{1},
and Chen Chen\IEEEauthorrefmark{4}
}
\IEEEauthorblockA{
\IEEEauthorrefmark{1}Department of Electrical and Electronic Engineering,
Institute of Science Tokyo, Tokyo, Japan\\
\IEEEauthorrefmark{2}School of Electrical and Electronic Engineering,
Nanyang Technological University, Singapore\\
\IEEEauthorrefmark{3}State Key Laboratory of Blockchain and Data Security,
Zhejiang University, Hangzhou, China\\
\IEEEauthorrefmark{4}School of Electrical Engineering,
Xi'an Jiaotong University, Xi'an, China\\
\IEEEauthorrefmark{1}\{yu.t.1805, kui.w.2c6a, yu.t.2c48\}@m.isct.ac.jp\\
\IEEEauthorrefmark{2}jian.zhong@ntu.edu.sg \quad
\IEEEauthorrefmark{3}zongdianli@zju.edu.cn \quad
\IEEEauthorrefmark{4}morningchen@xjtu.edu.cn
}
}
\maketitle

\begin{abstract}
Autonomous electric vehicles (AVs) offer zero dispatch delay for rapid critical load restoration during distribution outages. However, the dispatcher must operate under telemetry packet loss and delay while contending with reduced vehicle mobility from traffic signals darkened by outages and operational design domain (ODD) limits. We formulate AV dispatch on a coupled power, road, and fleet system as a partially observable Markov decision process (POMDP) and propose a world model planner grounded in network physics. A recurrent state-space model (RSSM) trained on logged episodes samples belief particles of the hidden system states from lossy telemetry. Candidate plans are scored across particles using a single step of network physics plus the continuation value from complete-information mixed-integer linear programming (MILP), while a trust region retains an expected-state MILP anchor unless most particles favor switching. On a coupled IEEE 33-bus and Sioux Falls testbed, the planner reduces weighted energy not served (wENS) by 52.9 kWh, or 14.7\%, compared with rolling MILP on stale telemetry, outperforms learned filtering and recurrent multi-agent reinforcement learning (MARL), closes 56\% of the gap to a complete-information oracle, and transfers to an IEEE 69-bus system without retuning. Further diagnostics confirm that physical plan scoring restores true decision rankings where purely neural value estimates rank nearly at random.
\end{abstract}


\section{Introduction}
\label{sec:intro}

\subsection{Background and Motivation}

Extreme weather events and cascading faults frequently cause widespread outages in distribution networks, threatening critical facilities such as hospitals, water pumping stations, and emergency shelters. Before main grid restoration, stationary backup generators and microgrid reconfiguration cannot dynamically reallocate power across isolated electrical islands. Mobile energy storage systems overcome this spatial barrier along urban roads \cite{ref1}--\cite{ref3}, yet human-driven vehicles suffer from lengthy driver mobilization and execution delays.

With vehicle-to-grid (V2G) capabilities, autonomous electric vehicles (AVs) eliminate driver mobilization and achieve zero dispatch delay \cite{ref4}, \cite{ref5}. However, autonomy tightly couples fleet mobility to grid disruptions, as demonstrated during the December 2025 San Francisco substation outage when darkened traffic signals stalled robotaxis and forced a service suspension \cite{ref6}. Post-outage AV dispatch therefore contends with three coupled barriers, namely slowdowns and stall risks at unpowered intersections, road networks contracted by debris and operational design domain (ODD) limits, and packet loss and latency across damaged communication links.

These couplings force the dispatcher into irreversible decisions under incomplete information \cite{ref7}, where delayed road or repair reports arrive only after vehicles are already committed en-route \cite{ref8}. Because en-route vehicles cannot turn back mid-link, every dispatch carries a steep opportunity cost. For example, sending an AV to a nearby hospital based on average estimates wastes the entire service window of a distant water station if the hospital feeder is repaired just before arrival. Effective dispatch thus hinges on the joint distribution of arrival and restoration times rather than a single deterministic state estimate.

Existing dispatch paradigms struggle under this physical and informational coupling. Mixed-integer linear programming (MILP) approaches require complete, real-time state awareness and produce brittle plans when fed stale or point-estimated telemetry \cite{ref2}, \cite{ref3}. Conversely, end-to-end reinforcement learning (RL) and black-box world models rely on neural value functions that lack physical inductive bias for power flow and road topology, failing to rank candidate plans reliably in rare outage scenarios \cite{ref9}--\cite{ref11}. Inferring credible physical state distributions from lossy telemetry while evaluating candidate plans through known network physics is therefore essential for resilient restoration \cite{ref12}--\cite{ref14}.

\subsection{Related Work}

\subsubsection{Mobile Energy Storage for Distribution Resilience}
Mathematical programming has been the primary tool for mobile energy storage dispatch \cite{ref15}, \cite{ref16}. Kim et al. \cite{ref1} proposed a two-stage stochastic model coordinating mobile storage routing and microgrid formation. Lei et al. \cite{ref2} and Yao et al. \cite{ref3} developed two-stage and rolling stochastic dispatch models across coupled distribution and road networks. Xiong et al. \cite{ref17} introduced multi-stage robust optimization with vehicle-to-grid response, while Liu et al. \cite{ref4} and Robbennolt et al. \cite{ref5} scheduled shared autonomous electric vehicles for critical loads and grid restoration. However, these optimization methods assume complete state awareness at every decision step. For sequential decision-making, Gautam et al. \cite{ref9} applied deep Q-learning to route movable energy resources, and Wang et al. \cite{ref18} proposed a hierarchical multi-agent reinforcement learning (MARL) framework to coordinate mobile power sources and repair crews under degraded communication. Yet these learning policies map raw observations directly to actions without maintaining an explicit posterior belief. In summary, existing mobile storage studies either rely on idealized observability or react directly to corrupted measurements without accounting for autonomous driving couplings and telemetry losses.

\subsubsection{Post-Outage Restoration Under Incomplete Information}
Extreme events often damage communication relays, leaving parts of the distribution feeder unobservable during restoration. Zhong et al. \cite{ref7} proposed a state inference method to estimate the energization status of unmonitored branches and buses prior to microgrid formation. Li et al. \cite{ref8} formulated post-earthquake electricity-gas restoration as a partially observable Markov decision process (POMDP), where repair vehicles gradually uncover damage through simulation-based belief updates. Nevertheless, these works infer damage solely within stationary energy networks and overlook road network uncertainty. For autonomous mobile storage, unobserved traffic congestion, link closures, and darkened signals directly govern travel times and whether a vehicle arrives before main grid repair, meaning stale road priors distort dispatch decisions even when grid faults are known. Consequently, resilient autonomous mobile storage dispatch requires joint inference across coupled power, road, and vehicle states rather than grid-only estimation.

\subsubsection{World Models for Partially Observable Planning}
World models learn compact latent dynamics from historical trajectories for predictive planning \cite{ref19}. Hafner et al. \cite{ref10}, \cite{ref20} introduced the recurrent state-space model (RSSM) in PlaNet and scaled discrete latent control in DreamerV3, while Hansen et al. \cite{ref21} proposed TD-MPC2 for latent model predictive control. Karamzade et al. \cite{ref22}, \cite{ref23} showed that recurrent world models filter hidden states under random observation delays, and Liu et al. \cite{ref24} combined a graph world model with rolling predictive control for integrated energy dispatch. However, Lambert et al. \cite{ref11} showed that prediction-trained models suffer from objective mismatch and rank actions poorly. In tightly constrained distribution networks, purely neural latent critics lack explicit awareness of power flow laws and combinatorial routing limits, causing value-ranking errors during rare outage contingencies. Therefore, applying world models to critical grid restoration calls for separating probabilistic state inference from physics-based plan evaluation.

\begin{figure}[t]
    \centering
    \includegraphics[width=\columnwidth]{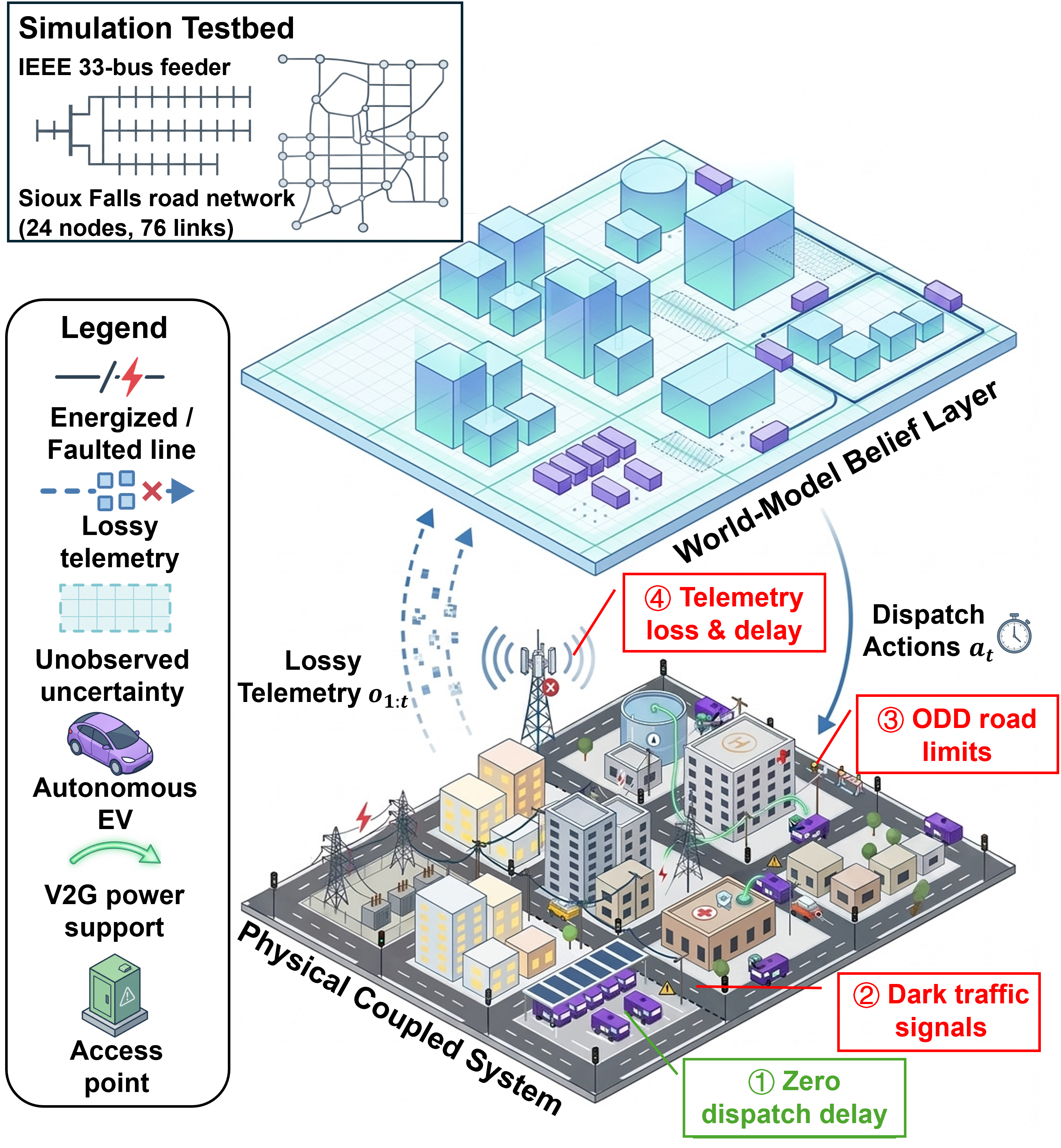}
   \caption{Coupled power, road, and autonomous fleet system on the IEEE 33-bus and Sioux Falls testbed. The physical layer captures zero dispatch delay, V2G support, dark signals, and ODD limits, while feeding lossy telemetry $o_{1:t}$ to the belief layer to generate dispatch actions $a_t$.}
    \label{fig:overview}
\end{figure}

\subsection{Contributions}

In summary, effective post-outage emergency dispatch of autonomous mobile energy storage requires addressing state uncertainty under lossy telemetry alongside combinatorial decision-making under strict network physics. To this end, we formulate emergency restoration on a coupled power, road, and fleet system as POMDP and propose a physics-grounded world model planning framework. This framework decouples probabilistic state inference from physical plan evaluation by using RSSM trained on logged trajectories to sample belief particles of the hidden system states from delayed and packet-dropped observations. Candidate plans are then scored across particles by combining a single step of exact power flow and traffic physics with the continuation value from complete-information MILP, while a majority-vote trust region prevents erratic switching caused by estimation noise.

Our key contributions are as follows:
\begin{enumerate}

    \item We formulate a POMDP model for post-outage AV dispatch on a coupled power, road, and fleet system, capturing zero dispatch delay alongside darkened traffic signals, ODD limits, and telemetry packet loss and latency.

    \item We propose a physics-grounded world model planner that samples physical belief particles via RSSM and scores candidate plans using network physics and complete-information MILP continuation values, overcoming black-box value ranking errors.

    \item We design a trust-region switching rule that anchors decisions at an expected-state MILP baseline and switches only when a majority of particles favor an alternative plan, enhancing stability under partial observability.

    \item We validate our planner on a coupled IEEE 33-bus and Sioux Falls testbed, reducing weighted energy not served (wENS) by 52.9 kWh, or 14.7\%, closing 56\% of the gap to a full-information oracle, and transferring to an IEEE 69-bus system without retuning.

\end{enumerate}

The rest of this paper is organized as follows. Section II presents the coupled system model and POMDP formulation. Section III details the proposed world model planner. Section IV reports comparative restoration experiments on the coupled testbed. Section V provides sensitivity, transfer, and ranking diagnostic analyses. Section VI concludes the paper.

\section{System Modeling and POMDP Formulation}

Post-outage distribution restoration constitutes a tightly coupled cyber-physical sequential decision problem, whose overall architecture is illustrated in Fig.~\ref{fig:overview}. Over a discrete decision horizon $\mathcal{T} = \{0, 1, \dots, T-1\}$ with step duration $\Delta t$ and total horizon length $T$, the underlying physical coupled system comprises a radial distribution network, a disrupted road network, and an AV fleet. At each time step $t \in \mathcal{T}$, the physical layer transmits a lossy telemetry sequence $o_{1:t}$ over degraded communication links to the world-model belief layer, which infers hidden network states and issues fleet dispatch actions $a_t$.

\subsection{Coupled Power-Road Network and Distribution Physics}

As depicted in the simulation testbed of Fig.~\ref{fig:overview}, the distribution network is modeled as a radial directed graph $\mathcal{G}_e = (\mathcal{N}_e, \mathcal{E}_e)$, where $\mathcal{N}_e$ denotes the set of buses including the substation root bus $0$, and $\mathcal{E}_e$ denotes the set of feeder branches. The road network is represented as a directed graph $\mathcal{G}_r = (\mathcal{N}_r, \mathcal{E}_r)$, where $\mathcal{N}_r$ is the set of road intersections and $\mathcal{E}_r$ is the set of directed road links. The autonomous mobile energy storage fleet is denoted by $\mathcal{V}$, where all vehicles initially park at a depot intersection $n^{\text{dep}} \in \mathcal{N}_r$ equipped with charging facilities. Critical load buses couple spatially with nearby road intersections through physical grid access points. We define the access point mapping set $\mathcal{M} \subseteq \mathcal{N}_e \times \mathcal{N}_r$, where each pair $(i, n) \in \mathcal{M}$ indicates that bus $i$ can receive mobile storage power through intersection $n$.

Extreme events induce multiple branch outages across the feeder, corresponding to the energized and faulted lines. We introduce a binary status variable $u_{ij,t} \in \{0, 1\}$ for each branch $(i,j) \in \mathcal{E}_e$ at time step $t$, where $u_{ij,t} = 1$ indicates an energized branch and $u_{ij,t} = 0$ indicates an open faulted branch. Each initially faulted branch $(i,j)$ is associated with a random repair completion time step $\tau_{ij}^{\text{rep}}$. The branch remains open prior to repair and automatically recloses with $u_{ij,t} = 1$ once $t \ge \tau_{ij}^{\text{rep}}$. The substation root bus maintains a fixed squared voltage magnitude $v_0 = 1.0\text{ p.u.}$ throughout the restoration horizon.

Under main-grid isolation and mobile storage islanded support, linearized distribution power flow equations govern nodal power balance and voltage profiles \cite{ref25}. For every non-root bus $i \in \mathcal{N}_e \setminus \{0\}$ and time step $t \in \mathcal{T}$, active and reactive power balance satisfy
\begin{align}
P_{i,t}^{\text{V2G}} - \left(P_{i,t}^{D} - P_{i,t}^{\text{shed}}\right) &= \sum_{(i,k)\in\mathcal{E}_e} P_{ik,t} - \sum_{(j,i)\in\mathcal{E}_e} P_{ji,t} \label{eq:p_balance}\\
Q_{i,t}^{\text{V2G}} - \left(Q_{i,t}^{D} - Q_{i,t}^{\text{shed}}\right) &= \sum_{(i,k)\in\mathcal{E}_e} Q_{ik,t} - \sum_{(j,i)\in\mathcal{E}_e} Q_{ji,t} \label{eq:q_balance}
\end{align}
where $P_{i,t}^{D}$ and $Q_{i,t}^{D}$ denote the active and reactive load demands at bus $i$ at time step $t$, while $P_{i,t}^{\text{V2G}}$ and $Q_{i,t}^{\text{V2G}}$ denote the total active and reactive power injected into bus $i$ by connected vehicles. The active load shedding $P_{i,t}^{\text{shed}}$ satisfies $0 \le P_{i,t}^{\text{shed}} \le P_{i,t}^{D}$, and reactive load shedding $Q_{i,t}^{\text{shed}}$ follows a constant power factor ratio given by $Q_{i,t}^{\text{shed}} = (Q_{i,t}^{D} / P_{i,t}^{D}) P_{i,t}^{\text{shed}}$ for buses with positive active demand, or zero otherwise.

For each branch $(i,j) \in \mathcal{E}_e$ at time step $t \in \mathcal{T}$, big-M voltage decoupling and branch thermal limits are enforced through
\begin{align}
v_{i,t} - v_{j,t} &\le 2\left(r_{ij} P_{ij,t} + x_{ij} Q_{ij,t}\right) + M(1 - u_{ij,t}) \label{eq:v_upper}\\
v_{i,t} - v_{j,t} &\ge 2\left(r_{ij} P_{ij,t} + x_{ij} Q_{ij,t}\right) - M(1 - u_{ij,t}) \label{eq:v_lower}\\
-u_{ij,t} P_{ij}^{\max} &\le P_{ij,t} \le u_{ij,t} P_{ij}^{\max} \label{eq:p_limit}\\
-u_{ij,t} Q_{ij}^{\max} &\le Q_{ij,t} \le u_{ij,t} Q_{ij}^{\max} \label{eq:q_limit}
\end{align}
where $v_{i,t}$ is the squared voltage magnitude at bus $i$, $r_{ij}$ and $x_{ij}$ are the resistance and reactance of branch $(i,j)$, $P_{ij,t}$ and $Q_{ij,t}$ are the branch active and reactive power flows, $P_{ij}^{\max}$ and $Q_{ij}^{\max}$ are the branch active and reactive flow capacities, and $M$ is a sufficiently large positive constant. All energized buses must remain within the allowable squared voltage bounds $v^{\min} \le v_{i,t} \le v^{\max}$, where $v^{\min}$ and $v^{\max}$ denote the lower and upper squared voltage limits. To reflect restoration urgency across hospitals, water stations, and residential loads in Fig.~\ref{fig:overview}, each bus $i \in \mathcal{N}_e$ is assigned a positive priority weight $w_i > 0$, yielding a single-step wENS of $\sum_{i \in \mathcal{N}_e} w_i P_{i,t}^{\text{shed}} \Delta t$.

\subsection{Autonomous Fleet Operations and V2G Coupling}

Unlike conventional mobile generators that require manual crew mobilization, autonomous mobile energy storage vehicles parked at the depot $n^{\text{dep}}$ or at grid access points respond immediately upon receiving dispatch commands $a_t$, achieving zero dispatch delay as marked in Fig.~\ref{fig:overview}. However, fleet mobility across the post-outage road network is directly degraded by power outages through darkened traffic signals, corresponding to the second coupling factor in Fig.~\ref{fig:overview}. For each road intersection $n \in \mathcal{N}_r$ and time step $t \in \mathcal{T}$, we introduce a binary signal energization variable $\sigma_{n,t} \in \{0, 1\}$, where $\sigma_{n,t} = 1$ if the distribution bus supplying intersection $n$ remains energized without load shedding, and $\sigma_{n,t} = 0$ when power loss darkens the traffic signals. Darkened signals slow intersection clearance and inflate the realized travel time $\tau_{nl,t}$ on every directed road link $(n, l) \in \mathcal{E}_r$ between intersections $n$ and $l$ according to
\begin{equation}
\tau_{nl,t} = \tau_{nl}^{\text{free}} \left(1 + \alpha^{\text{dark}} (1 - \sigma_{n,t} \sigma_{l,t})\right) \label{eq:travel_time}
\end{equation}
where $\tau_{nl}^{\text{free}}$ denotes the nominal free-flow travel time on link $(n, l)$ and $\alpha^{\text{dark}} > 0$ denotes the travel time inflation factor under darkened traffic signals.

Severe weather and physical debris also push damaged road segments beyond the ODD of autonomous vehicles, corresponding to the third coupling factor in Fig.~\ref{fig:overview}. We define a binary traversability indicator $\rho_{nl,t} \in \{0, 1\}$ for each link $(n, l) \in \mathcal{E}_r$ at time step $t$, where $\rho_{nl,t} = 1$ indicates that link $(n, l)$ lies within the ODD and remains open to autonomous transit, and $\rho_{nl,t} = 0$ indicates an impassable link. For each vehicle $m \in \mathcal{V}$, we introduce binary variables $x_{m,n,t} \in \{0, 1\}$ indicating whether vehicle $m$ is parked at intersection $n \in \mathcal{N}_r$ at time step $t$, $y_{m,nl,t} \in \{0, 1\}$ indicating whether vehicle $m$ is traversing link $(n, l) \in \mathcal{E}_r$ during time step $t$, and $c_{m,i,t} \in \{0, 1\}$ indicating whether vehicle $m$ is electrically connected to distribution bus $i \in \mathcal{N}_e$ at time step $t$. Vehicle routing, grid coupling, and spatial exclusivity are enforced for all $m \in \mathcal{V}$ and $t \in \mathcal{T}$ through
\begin{align}
y_{m,nl,t} &\le \rho_{nl,t}, \quad \forall (n, l) \in \mathcal{E}_r \label{eq:odd_limit}\\
c_{m,i,t} &\le \sum_{(i,n) \in \mathcal{M}} x_{m,n,t}, \quad \forall i \in \mathcal{N}_e \label{eq:ap_coupling}\\
\sum_{n \in \mathcal{N}_r} x_{m,n,t} &+ \sum_{(n,l) \in \mathcal{E}_r} y_{m,nl,t} = 1 \label{eq:spatial_excl}\\
\sum_{i \in \mathcal{N}_e} c_{m,i,t} &\le \sum_{n \in \mathcal{N}_r} x_{m,n,t} \label{eq:bus_excl}
\end{align}
where \eqref{eq:odd_limit} restricts routing to ODD-compliant links, \eqref{eq:ap_coupling} permits electrical coupling to bus $i$ only when parked at an intersection mapped in $\mathcal{M}$, and \eqref{eq:spatial_excl}--\eqref{eq:bus_excl} ensure that each vehicle occupies a single spatial state and connects to at most one distribution bus at any time step. Once vehicle $m$ enters link $(n, l)$ from intersection $n$ at time step $t$, it remains in transit for $\lceil \tau_{nl,t} / \Delta t \rceil$ time steps before arriving at intersection $l$, during which power exchange is prohibited.

Corresponding to the V2G power support mechanism in Fig.~\ref{fig:overview}, let $p_{m,t}^{\text{dis}} \ge 0$ and $p_{m,t}^{\text{chg}} \ge 0$ denote the active discharging and charging powers of vehicle $m \in \mathcal{V}$ at time step $t$, and let $q_{m,t}^{\text{V2G}}$ denote its reactive power output. Individual converter power limits are governed by
\begin{align}
0 \le p_{m,t}^{\text{dis}} &\le p^{\text{max}} \sum_{i \in \mathcal{N}_e} c_{m,i,t} \label{eq:p_dis_limit}\\
0 \le p_{m,t}^{\text{chg}} &\le p^{\text{max}} \sum_{i \in \mathcal{N}_e} c_{m,i,t} \label{eq:p_chg_limit}\\
-q^{\text{max}} \sum_{i \in \mathcal{N}_e} c_{m,i,t} \le q_{m,t}^{\text{V2G}} &\le q^{\text{max}} \sum_{i \in \mathcal{N}_e} c_{m,i,t} \label{eq:q_v2g_limit}
\end{align}
where $p^{\text{max}}$ and $q^{\text{max}}$ represent the maximum active and reactive power ratings of each vehicle. The aggregate active and reactive power injections $P_{i,t}^{\text{V2G}}$ and $Q_{i,t}^{\text{V2G}}$ into bus $i \in \mathcal{N}_e$ at time step $t$ are given by
\begin{align}
P_{i,t}^{\text{V2G}} &= \sum_{m \in \mathcal{V}} c_{m,i,t} \left(p_{m,t}^{\text{dis}} - p_{m,t}^{\text{chg}}\right) \label{eq:agg_p}\\
Q_{i,t}^{\text{V2G}} &= \sum_{m \in \mathcal{V}} c_{m,i,t} q_{m,t}^{\text{V2G}} \label{eq:agg_q}
\end{align}
Let $e_{m,t}$ denote the stored battery energy of vehicle $m$ at time step $t$. Accounting for conversion losses and propulsion consumption, battery energy dynamics and safe operating bounds satisfy
\begin{align}
e_{m,t+1} &= e_{m,t} + \left(\eta^{\text{chg}} p_{m,t}^{\text{chg}} - \frac{p_{m,t}^{\text{dis}}}{\eta^{\text{dis}}}\right) \Delta t \nonumber\\
&\quad - \sum_{(n,l) \in \mathcal{E}_r} \gamma^{\text{drv}} d_{nl} y_{m,nl,t} \label{eq:soc_dyn}\\
e^{\text{min}} &\le e_{m,t} \le e^{\text{max}} \label{eq:soc_bounds}
\end{align}
where $\eta^{\text{chg}}$ and $\eta^{\text{dis}}$ denote the battery charging and discharging efficiencies, $\gamma^{\text{drv}}$ denotes the driving energy consumption rate per unit distance, $d_{nl}$ is the physical length of road link $(n, l)$, and $e^{\text{min}}$ and $e^{\text{max}}$ denote the minimum reserve energy and maximum battery capacity.

\subsection{Lossy Telemetry and Partial Observability}

Post-outage power loss and severe weather deplete cellular base station backup batteries and degrade wireless links, exposing field measurements from the distribution grid and road infrastructure to severe communication impairments as indicated by the damaged communication tower and fourth coupling factor in Fig.~\ref{fig:overview}. Let $\mathcal{I}^{\text{tel}}$ denote the set of field telemetry channels deployed across the power and road networks, where each channel $h \in \mathcal{I}^{\text{tel}}$ monitors an environmental state component $z_{h,t}$ at time step $t \in \mathcal{T}$. The monitored components $\{z_{h,t}\}_{h \in \mathcal{I}^{\text{tel}}}$ encompass feeder branch statuses $u_{ij,t}$, nodal active and reactive load demands $P_{i,t}^{D}$ and $Q_{i,t}^{D}$, link travel times $\tau_{nl,t}$, and ODD traversability indicators $\rho_{nl,t}$.

At each time step $t \in \mathcal{T}$, successful packet delivery on channel $h$ is modeled by a binary reception indicator $\beta_{h,t} \in \{0, 1\}$ drawn from a Bernoulli distribution
\begin{equation}
\beta_{h,t} \sim \text{Bernoulli}\left(1 - \epsilon_h^{\text{drop}}\right) \label{eq:bernoulli_drop}
\end{equation}
where $\epsilon_h^{\text{drop}} \in [0, 1)$ denotes the packet drop probability of channel $h$, with $\beta_{h,t} = 1$ indicating successful reception and $\beta_{h,t} = 0$ indicating a dropped packet. Each successfully delivered packet experiences an integer communication latency $\delta_{h,t} \in \{0, 1, \dots, \delta^{\max}\}$, where $\delta^{\max}$ denotes the maximum permissible communication delay in time steps. Consequently, a measurement generated at time step $\kappa$ with $\beta_{h,\kappa} = 1$ arrives at the central dispatcher at time step $\kappa + \delta_{h,\kappa}$.

Owing to packet drops and asynchronous latencies, the received measurement $o_{h,t}$ for channel $h$ at time step $t$ reflects only the most recently generated packet arriving at that step. Defining the set of generation time steps for packets arriving on channel $h$ at time step $t$ as $\mathcal{K}_{h,t} = \{\kappa \le t \mid \beta_{h,\kappa} = 1,\ \kappa + \delta_{h,\kappa} = t\}$, the received observation component $o_{h,t}$ is given by
\begin{equation}
o_{h,t} = \begin{cases} z_{h,\kappa^*}, & \text{if } \mathcal{K}_{h,t} \neq \varnothing \\ \varnothing, & \text{if } \mathcal{K}_{h,t} = \varnothing \end{cases} \label{eq:lossy_obs}
\end{equation}
where $\kappa^* = \max \mathcal{K}_{h,t}$ selects the freshest timestamp when multiple delayed packets arrive simultaneously, and $\varnothing$ denotes a null observation indicating no valid measurement update at time step $t$.

In contrast, autonomous mobile energy storage vehicles report their internal states directly to the dispatcher over dedicated fleet telemetry links, providing exact observations of intersection parking states $x_{m,n,t}$, link transit states $y_{m,nl,t}$, bus connection states $c_{m,i,t}$, and battery energy levels $e_{m,t}$ for all $m \in \mathcal{V}$. Concatenating the exact fleet states with the degraded infrastructure measurements $\{o_{h,t}\}_{h \in \mathcal{I}^{\text{tel}}}$ yields the single-step observation vector $o_t$, and accumulating observations up to time step $t$ forms the lossy telemetry sequence $o_{1:t} = \{o_1, \dots, o_t\}$.

\subsection{POMDP Formulation of Emergency Restoration}

Combining the coupled physical dynamics and degraded telemetry mechanisms, we formulate post-outage distribution network restoration as a finite-horizon POMDP defined by the tuple $\langle \mathcal{S}, \mathcal{A}, \mathcal{P}, \mathcal{R}, \Omega, \mathcal{O}, \gamma \rangle$.

At each time step $t \in \mathcal{T}$, the global system state $s_t \in \mathcal{S}$ comprises the directly observable fleet state $s_t^{\text{veh}}$ and the partially observable environmental state $s_t^{\text{env}}$, written as $s_t = (s_t^{\text{veh}}, s_t^{\text{env}})$. Specifically, $s_t^{\text{veh}} = \{x_{m,n,t}, y_{m,nl,t}, c_{m,i,t}, e_{m,t}, \tau_{m,t}^{\text{rem}}\}_{m \in \mathcal{V}}$ records intersection parking, link transit, bus connection, battery energy, and remaining transit steps $\tau_{m,t}^{\text{rem}}$ for every vehicle $m \in \mathcal{V}$. Meanwhile, $s_t^{\text{env}} = \{u_{ij,t}, \tau_{ij}^{\text{rep}}, P_{i,t}^{D}, Q_{i,t}^{D}, \sigma_{n,t}, \tau_{nl,t}, \rho_{nl,t}\}$ encompasses feeder branch statuses, latent repair completion times, nodal demands, traffic signal energization states, link travel times, and ODD traversability indicators. The joint dispatch action $a_t = \{a_{m,t}\}_{m \in \mathcal{V}} \in \mathcal{A}$ issued by the central dispatcher specifies routing choices, access point connection commands, and active and reactive power setpoints for each vehicle $m \in \mathcal{V}$.

The state transition probability kernel $\mathcal{P}(s_{t+1} \mid s_t, a_t)$ is governed jointly by distribution power flow physics, stochastic branch repair progressions, outage-induced signal degradation, and fleet kinematic and battery dynamics. The observation space $\Omega$ spans all feasible composite telemetry vectors, and the observation emission probability $\mathcal{O}(o_t \mid s_t)$ is induced by the Bernoulli packet drops and random latencies in equations \eqref{eq:bernoulli_drop} and \eqref{eq:lossy_obs}.

To prioritize critical loads such as hospitals and water stations under limited fleet capacity, the single step reward function $\mathcal{R}(s_t, a_t)$ is defined as the negative single step wENS
\begin{equation}
\mathcal{R}(s_t, a_t) = -\sum_{i \in \mathcal{N}_e} w_i P_{i,t}^{\text{shed}} \Delta t \label{eq:reward_def}
\end{equation}
where nodal load shedding $P_{i,t}^{\text{shed}}$ is determined by solving the distribution power balance equations under current branch statuses and V2G injections. Under partial observability, the dispatcher maintains a posterior belief distribution $b_t(s_t) = p(s_t \mid o_{1:t}, a_{0:t-1})$ over latent states from the lossy telemetry sequence $o_{1:t}$ and past actions $a_{0:t-1}$. The restoration objective is to determine a causal policy $\pi$ mapping interaction histories to feasible actions $a_t$ that maximizes the expected cumulative discounted reward
\begin{equation}
\max_{\pi} \ \mathbb{E}_{\pi} \left[ \sum_{t=0}^{T-1} \gamma^t \mathcal{R}(s_t, a_t) \right] \label{eq:pomdp_obj}
\end{equation}
where $\gamma \in (0, 1]$ denotes the discount factor.

\begin{figure*}[t]
    \centering
    \includegraphics[width=\textwidth]{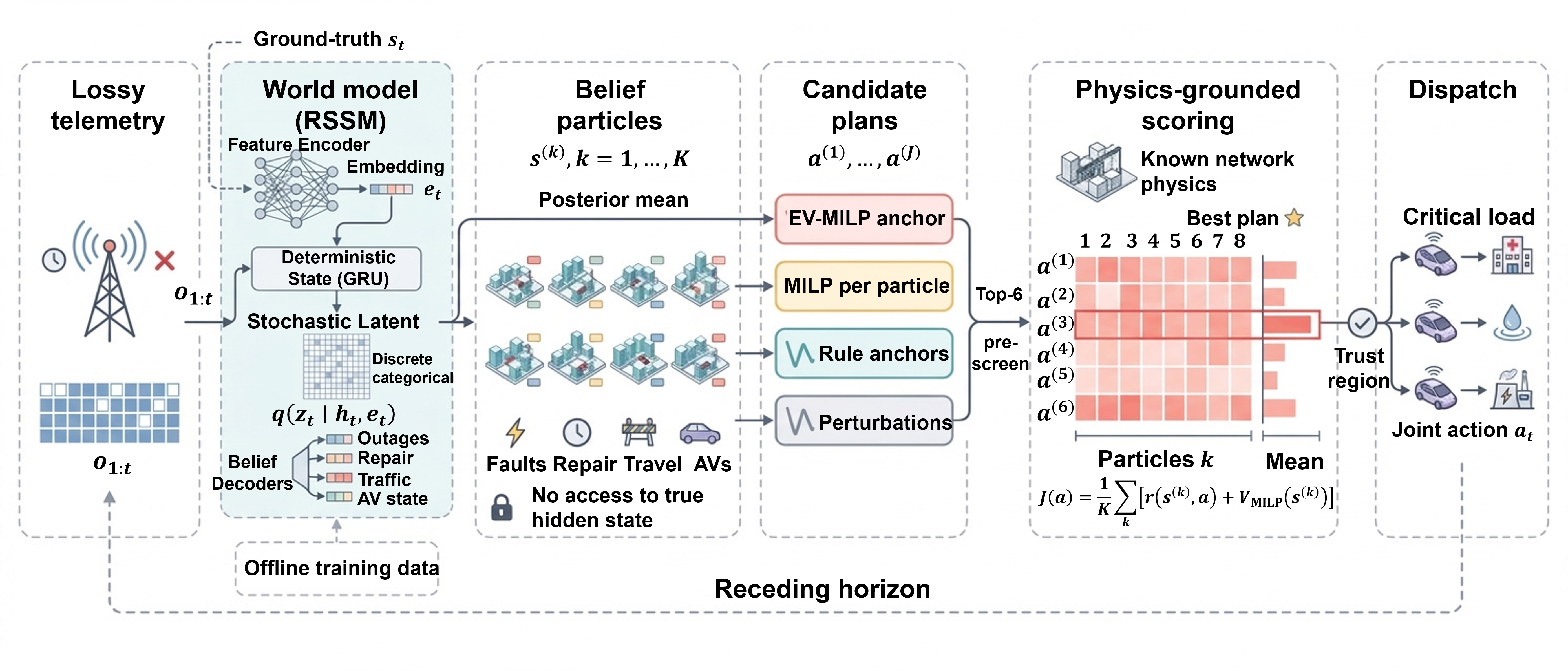}
    \caption{Architecture of the proposed physics grounded world model planning framework integrating belief particle inference, candidate generation, physics grounded scoring, and trust region dispatch.}
    \label{fig:framework}
\end{figure*}

\section{Physics Grounded World Model Planning Framework}

To enable effective online restoration decisions under severe telemetry loss and nonlinear physical coupling, we propose a physics grounded world model planning framework whose closed loop architecture is illustrated in Fig.~\ref{fig:framework}. The framework decouples high dimensional partially observable state inference from exact combinatorial dispatch optimization by executing four coordinated stages at each receding horizon time step. First, an RSSM extracts compact latent representations from lossy telemetry histories and generates multiple belief particles alongside a posterior mean state characterizing grid and road uncertainties. Second, a multi source candidate generator combines expected value planning anchors, per particle optimization plans, heuristic rule anchors, and neighborhood perturbations to form a diverse action pool, followed by rapid pre screening to retain the top six candidates. Third, a physics grounded scoring module integrates known distribution and road physics with a full information MILP terminal value function to evaluate expected restoration performance across all belief particles. Finally, a trust region filter suppresses aggressive dispatch deviations caused by inference errors and outputs a safe joint action $a_t$ to route autonomous mobile energy storage vehicles toward critical loads.

\subsection{Recurrent State Space World Model and Belief Particle Generation}

As shown in the left of Fig.~\ref{fig:framework}, the world model receives lossy telemetry $o_t$ at each discrete time step $t \in \mathcal{T}$ and tracks partially observable system evolution through a three layer latent architecture. First, a feature encoder $f^{\text{enc}}$ maps the current observation vector $o_t$ together with its valid channel mask into a low dimensional observation embedding $e_t = f^{\text{enc}}(o_t)$, where $e_t$ carries a single time index and is distinct from individual vehicle battery energy $e_{m,t}$. Second, a gated recurrent unit $f^{\text{gru}}$ integrates the previous deterministic hidden state $h_{t-1}$, stochastic latent vector $z_{t-1}$, and executed joint action $a_{t-1}$ to update the current deterministic recurrent state
\begin{equation}
h_t = f^{\text{gru}}(h_{t-1}, z_{t-1}, a_{t-1}) \label{eq:gru_update}
\end{equation}
where $h_t$ compresses historical telemetry $o_{1:t-1}$ and past control trajectories into a compact recurrent summary and is distinct from the telemetry channel index $h$.

Because post outage branch outages and road blockages exhibit discrete multi modal structures, unimodal Gaussian latent distributions cannot accurately represent bimodal probabilities of simultaneous feeder faults or repair completions. Following discrete latent world modeling \cite{ref21}, we parameterize the stochastic latent vector $z_t$ as a concatenation of multiple categorical variables drawn from discrete probability distributions, where $z_t$ represents the system latent vector distinct from individual monitored telemetry scalars $z_{h,t}$. Conditioned on the deterministic state $h_t$, the world model constructs a transition prior distribution $p_{\theta}(z_t \mid h_t)$ for forward rollout without new observations and a posterior inference distribution $q_{\theta}(z_t \mid h_t, e_t)$ for online belief filtering, where $\theta$ denotes the vector of all trainable neural network parameters.

Combining the deterministic state $h_t$ and stochastic latent vector $z_t$, multi head belief decoders reconstruct the four core state categories highlighted in Fig.~\ref{fig:framework}, namely feeder branch outages, remaining repair times, link travel times with ODD traversability, and vehicle states, expressed jointly as the generative distribution $p_{\theta}(s_t \mid h_t, z_t)$. During offline training, trajectories and ground truth states $s_t$ generated by the high fidelity simulator are used to optimize $\theta$ end to end by minimizing the variational free energy loss
\begin{align}
\mathcal{L}^{\text{wm}}(\theta) &= \mathbb{E}_{q_{\theta}} \Bigg[ \sum_{t=0}^{T-1} \Big( -\ln p_{\theta}(s_t \mid h_t, z_t) \nonumber\\
&\quad + \beta^{\text{kl}} D^{\text{KL}}\!\left( q_{\theta}(z_t \mid h_t, e_t) \,\|\, p_{\theta}(z_t \mid h_t) \right) \Big) \Bigg] \label{eq:wm_loss}
\end{align}
where $\mathcal{L}^{\text{wm}}(\theta)$ denotes the offline world model training objective, $\beta^{\text{kl}} > 0$ denotes the divergence regularization weight distinct from the reception indicator $\beta_{h,t}$, and $D^{\text{KL}}$ denotes the Kullback Leibler divergence operator. Straight through gradient estimation \cite{ref26} is applied to backpropagate gradients through discrete categorical latent sampling.

During online receding horizon planning, the central dispatcher has no access to the true hidden environmental state $s_t$. At each decision step $t$, the model updates $h_t$, computes the posterior distribution $q_{\theta}(z_t \mid h_t, e_t)$, and draws $K$ independent stochastic latent samples $z_t^{(k)} \sim q_{\theta}(z_t \mid h_t, e_t)$, where $K$ is the total particle count and $k \in \{1, \dots, K\}$ indexes each belief particle. Each latent sample is decoded into an environmental state hypothesis and anchored directly with the exact fleet telemetry state $s_t^{\text{veh}}$ to eliminate reconstruction error on known vehicle locations and battery levels, yielding the $K$ belief particles $\{s^{(k)}\}_{k=1}^{K}$ in Fig.~\ref{fig:framework}. Furthermore, averaging across all particles produces the posterior mean state
\begin{equation}
s^{\text{mean}} = \frac{1}{K} \sum_{k=1}^{K} s^{(k)} \label{eq:post_mean}
\end{equation}
where binary branch statuses and road traversability indicators retain continuous expected probabilities in $s^{\text{mean}}$ to serve as deterministic inputs for expected value planning.

\subsection{Multi Source Candidate Plan Generation and Pre Screening}

In large scale coupled power and road networks, fleet routing, access point coupling, and charging or discharging power form a high dimensional mixed integer action space. Evaluating every feasible joint action across multiple belief scenarios would violate online dispatch time budgets. To address this challenge, the multi source candidate generator integrates model based optimization anchors, domain heuristics, and local neighborhood search to construct a compact pool of $J$ promising candidate actions $\mathcal{A}^{\text{cand}} = \{a^{(1)}, \dots, a^{(J)}\}$, where $j \in \{1, \dots, J\}$ indexes each candidate plan. The candidate pool is formed by the union of four complementary subsets
\begin{equation}
\mathcal{A}^{\text{cand}} = \mathcal{A}^{\text{ev}} \cup \mathcal{A}^{\text{part}} \cup \mathcal{A}^{\text{rule}} \cup \mathcal{A}^{\text{pert}} \label{eq:cand_union}
\end{equation}
where $\mathcal{A}^{\text{ev}}$, $\mathcal{A}^{\text{part}}$, $\mathcal{A}^{\text{rule}}$, and $\mathcal{A}^{\text{pert}}$ correspond to the four generation branches in Fig.~\ref{fig:framework}.

The expected value MILP anchor subset $\mathcal{A}^{\text{ev}}$ treats the continuous posterior mean state $s^{\text{mean}}$ as a deterministic equivalent scenario and solves a deterministic multi period MILP over a lookahead window of $H$ time steps, extracting its first step optimal joint command as a global baseline anchor. While this anchor balances multi period load trajectories and intertemporal battery energy allocation, state averaging can become conservative under bimodal feeder faults. To capture discrete topological realizations, the per particle MILP subset $\mathcal{A}^{\text{part}}$ treats each sampled belief particle $s^{(k)}$ for $k \in \{1, \dots, K\}$ as a deterministic scenario and independently solves a single scenario MILP over the same lookahead window $H$, producing $K$ targeted dispatch plans tailored to specific outage and road blockage realizations.

The heuristic rule anchor subset $\mathcal{A}^{\text{rule}}$ contributes $G^{\text{rule}}$ fast fallback plans derived from operational domain rules without solving integer programs. Specifically, two complementary rule policies are constructed, namely a criticality weighted dispatch rule that ranks de energized buses in descending order of $w_i P_{i,t}^{D}$ and assigns the highest energy vehicles to the nearest access points, and a fastest arrival response rule that accounts for darkened signal travel inflation and ODD restrictions to dispatch vehicles toward the closest reachable de energized access points. These rule anchors guarantee reliable lower bound performance when latent state inference uncertainty is high. Furthermore, the neighborhood perturbation subset $\mathcal{A}^{\text{pert}}$ generates $G^{\text{pert}}$ mutated candidates by applying structured local variations to the above anchor plans.

Combining all four branches yields $J = 1 + K + G^{\text{rule}} + G^{\text{pert}}$ raw candidates. Before invoking computationally intensive multi particle physics rollouts and terminal value evaluations, the planner executes a two step pre screening procedure. First, duplicate plans and actions violating the exact fleet state $s_t^{\text{veh}}$ or known ODD road closures are eliminated. Second, each remaining candidate $a^{(j)}$ is evaluated under the posterior mean state $s^{\text{mean}}$ using a lightweight surrogate score $S^{\text{scr}}(a^{(j)})$ defined as
\begin{align}
S^{\text{scr}}(a^{(j)}) &= -\sum_{i \in \mathcal{N}_e} w_i \hat{P}_{i,t}^{\text{shed}}(s^{\text{mean}}, a^{(j)}) \Delta t \nonumber\\
&\quad - \lambda^{\text{scr}} \sum_{m \in \mathcal{V}} \tau_{m,t}^{\text{arr}}(a^{(j)}) \label{eq:prescreen_score}
\end{align}
where $\hat{P}_{i,t}^{\text{shed}}(s^{\text{mean}}, a^{(j)})$ denotes the estimated single step active load shedding under posterior mean state $s^{\text{mean}}$ and candidate action $a^{(j)}$, $\tau_{m,t}^{\text{arr}}(a^{(j)})$ denotes the estimated remaining arrival travel time for vehicle $m$ to reach its assigned access point under action $a^{(j)}$, and $\lambda^{\text{scr}} > 0$ denotes the travel time penalty weight. Candidates are ranked in descending order of $S^{\text{scr}}(a^{(j)})$, and the top $N^{\text{top}} = 6$ candidates $\{a^{(1)}, \dots, a^{(6)}\}$ are retained for physics grounded scoring.

\subsection{Physics Grounded Scoring and Trust Region Dispatch}

Relying solely on neural networks to roll out multi step latent rewards risks violating hard physical constraints. Therefore, known distribution and road physics guide candidate evaluation. Let $\mathcal{A}^{\text{top}} = \{a^{(1)}, \dots, a^{(6)}\}$ denote the set of six candidates retained after pre screening. For each candidate plan $a^{(j)} \in \mathcal{A}^{\text{top}}$ and each belief particle $s^{(k)}$ for $k \in \{1, \dots, K\}$, the planner directly applies the distribution power flow equations \eqref{eq:p_balance} through \eqref{eq:q_limit}, the signalized travel time equation \eqref{eq:travel_time}, and the battery energy equations \eqref{eq:soc_dyn} and \eqref{eq:soc_bounds} to compute the physically exact single step reward $r(s^{(k)}, a^{(j)})$ via \eqref{eq:reward_def} and the propagated next state $s^{(k),\text{next}}$.

To prevent myopic dispatch decisions during cross network vehicle relocation while avoiding multi step autoregressive error accumulation in the world model, a full information MILP terminal value oracle $V^{\text{MILP}}(s^{(k),\text{next}})$ is evaluated at the propagated state $s^{(k),\text{next}}$. Initialized from $s^{(k),\text{next}}$, this oracle solves a deterministic multi period restoration MILP over the remaining lookahead horizon of $H - 1$ time steps to quantify residual load restoration potential. This forms the six by $K$ evaluation matrix in Fig.~\ref{fig:framework}, where the expected composite score $J^{\text{plan}}(a^{(j)})$ of candidate $a^{(j)}$ across all belief particles is computed as
\begin{equation}
J^{\text{plan}}(a^{(j)}) = \frac{1}{K} \sum_{k=1}^{K} \left[ r(s^{(k)}, a^{(j)}) + \gamma V^{\text{MILP}}\!\left(s^{(k),\text{next}}\right) \right] \label{eq:plan_score}
\end{equation}
where $\gamma$ denotes the discount factor. The planner then selects the highest scoring candidate as the optimal candidate plan
\begin{equation}
a^{\text{best}} = \arg\max_{a^{(j)} \in \mathcal{A}^{\text{top}}} J^{\text{plan}}(a^{(j)}) \label{eq:best_plan}
\end{equation}

When post outage packet drop rates are severe, the $K$ belief particles generated by the world model exhibit substantial state dispersion. Directly executing $a^{\text{best}}$ based on finite particle samples can suffer from inference overfitting, triggering oscillatory vehicle routing or overly aggressive cross feeder relocations. To safeguard online execution, a belief uncertainty aware trust region filter is applied prior to dispatch.

Specifically, the highest scoring plan within the conservative anchor union $\mathcal{A}^{\text{ev}} \cup \mathcal{A}^{\text{rule}}$ is designated as the safe baseline anchor $a^{\text{base}}$. We define the normalized dispatch deviation $D^{\text{tr}}(a^{\text{best}}, a^{\text{base}})$ to quantify differences in vehicle target access point assignments and active or reactive power setpoints between $a^{\text{best}}$ and $a^{\text{base}}$, while computing the empirical dispersion $\psi^{\text{bel}}$ across the $K$ belief particles over branch outage and road traversability states. The permissible trust region radius $\zeta^{\text{tr}}$ shrinks adaptively as particle dispersion grows according to $\zeta^{\text{tr}} = \bar{\zeta}^{\text{tr}} / (1 + \psi^{\text{bel}})$, where $\bar{\zeta}^{\text{tr}} > 0$ denotes the nominal trust region radius constant. The receding horizon joint dispatch action $a_t$ executed at time step $t$ is determined by the trust region gating rule
\begin{equation}
a_t = \begin{cases}
a^{\text{best}}, & \text{if } D^{\text{tr}}(a^{\text{best}}, a^{\text{base}}) \le \zeta^{\text{tr}} \\
& \quad \text{and } J^{\text{plan}}(a^{\text{best}}) > J^{\text{plan}}(a^{\text{base}}) \\
a^{\text{base}}, & \text{otherwise}
\end{cases} \label{eq:trust_region}
\end{equation}
When the optimal candidate satisfies the trust region bound and strictly outperforms the baseline anchor, $a^{\text{best}}$ is executed to capture multi particle planning gains. Otherwise, execution falls back to the conservative baseline action $a^{\text{base}}$. As shown in the rightmost block of Fig.~\ref{fig:framework}, the resulting joint action $a_t$ is dispatched immediately to the autonomous mobile energy storage fleet, mobilizing vehicles with zero dispatch delay toward critical load access points such as hospitals and water stations for emergency V2G support before advancing to the next receding horizon step.

\subsection{Receding Horizon Closed Loop Execution}

Across the restoration horizon from $t = 0$ to $T - 1$, the four modules operate in an online receding horizon closed loop as shown at the bottom of Fig.~\ref{fig:framework}. At each time step $t$, after inferring belief particles, scoring multi source candidates, and applying trust region filtering, the central dispatcher executes only the immediate joint dispatch action $a_t$. The coupled power and road system then advances to the next state $s_{t+1}$ and transmits a new lossy telemetry observation $o_{t+1}$ back to the dispatcher. At time step $t + 1$, the recurrent state space world model integrates $o_{t+1}$ and $a_t$ into the deterministic recurrent state $h_{t+1}$ to update the posterior belief particles. This receding horizon feedback mechanism continuously absorbs delayed packet arrivals and progressive feeder repair updates to correct early inference deviations, while parallel particle evaluation ensures timely execution within each dispatch interval $\Delta t$.

\section{Comparative Restoration Experiments}

This section evaluates the proposed physics grounded world model planning framework on coupled power and road testbeds. We first validate the empirical outage duration model and linearized distribution power flow accuracy. We then benchmark restoration performance, tail risk, and online runtime against rule based, optimization, and reinforcement learning baselines across standard test scenarios, out of distribution shift scenarios, and a detailed spatiotemporal dispatch case study.

\subsection{Test Systems, Physical Validation, and Setup}

Experiments are conducted on two coupled power and road test systems of distinct scales. System 1 couples the IEEE 33 bus radial distribution feeder with the Sioux Falls road network comprising 24 intersections and 76 directed road links. Three critical infrastructure facilities are located on the feeder, namely a hospital at bus 17 with priority weight $w_i = 3$ and rated active demand $160\text{ kW}$, a water station at bus 32 with $w_i = 2$ and rated demand $120\text{ kW}$, and an emergency shelter at bus 24 with $w_i = 1$ and rated demand $80\text{ kW}$. Post outage demand multipliers are drawn uniformly from $[0.5, 0.9]$. Distribution buses 16, 13, 31, 29, and 23 couple spatially to their nearest road intersections via the access point mapping $\mathcal{M}$ to enable grid forming mobile energy storage support. System 2 couples the IEEE 69 bus distribution feeder with the Eastern Massachusetts road network comprising 74 intersections and 258 directed road links, with free flow link travel times scaled to match the mean path length of System 1. System 2 evaluates zero shot cross network transfer without any parameter retuning.

Each restoration episode spans $120\text{ min}$ over $T = 24$ decision steps of duration $\Delta t = 5\text{ min}$, while the underlying physical system evolves at a resolution of $1\text{ min}$. At $t = 0$, between one and three distribution branches experience simultaneous faults. Each faulted branch draws its random repair completion step $\tau_{ij}^{\text{rep}}$ from a lognormal distribution with log minute mean $\mu = 4.38$ and standard deviation $\sigma = 1.09$, fitted to 1.73 million recorded outages in the EAGLE I dataset. Approximately $35\%$ of faults persist beyond the $120\text{ min}$ restoration window, requiring sustained mobile storage support. On the road network, severe weather closes $5\%$ to $25\%$ of links, while an additional $20\%$ lie outside the ODD boundary. Darkened traffic signals at de energized intersections double adjacent link travel times with $\alpha^{\text{dark}} = 1.0$ and induce a $5\text{ min}$ intersection stall with probability $0.2$. The default autonomous mobile energy storage fleet contains $|\mathcal{V}| = 12$ vehicles, with additional experiments conducted for $6$ and $24$ vehicles to verify fleet scalability. Each vehicle carries an $80\text{ kWh}$ battery with an $8\text{ kWh}$ minimum energy floor and a $40\text{ kW}$ maximum active discharge power rating. Vehicles report positions and battery energy, distribution buses transmit outage alarms and voltage measurements, and a random $30\%$ subset of road links reports speeds at each step. All telemetry packets experience uniform packet drop rates $\epsilon_h^{\text{drop}} \in [0.1, 0.6]$ and asynchronous communication delays $\delta_{h,t} \in \{0, 1, 2, 3\}$ steps. The dataset comprises separate development scenarios, 200 validation scenarios, 500 standard test scenarios, and 200 extreme shift scenarios combining contiguous road damage with packet drop rates between $0.7$ and $0.8$.

\begin{figure}[t]
    \centering
    \includegraphics[width=0.80\columnwidth]{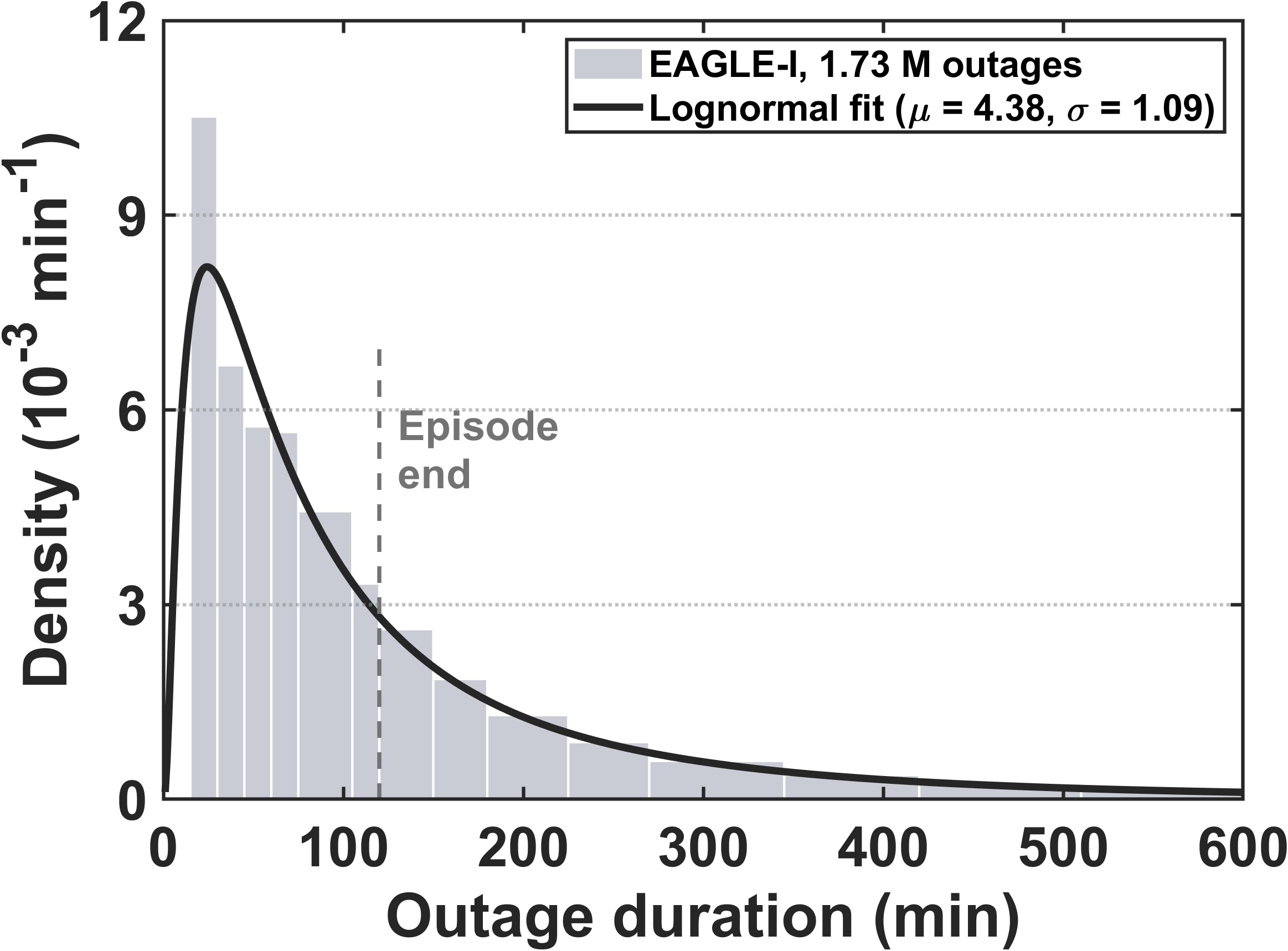}
    \caption{Empirical outage durations from 1.73 million EAGLE I records and the fitted lognormal repair distribution.}
    \label{fig:repair_dist}
\end{figure}

\begin{figure}[t]
    \centering
    \includegraphics[width=0.70\columnwidth]{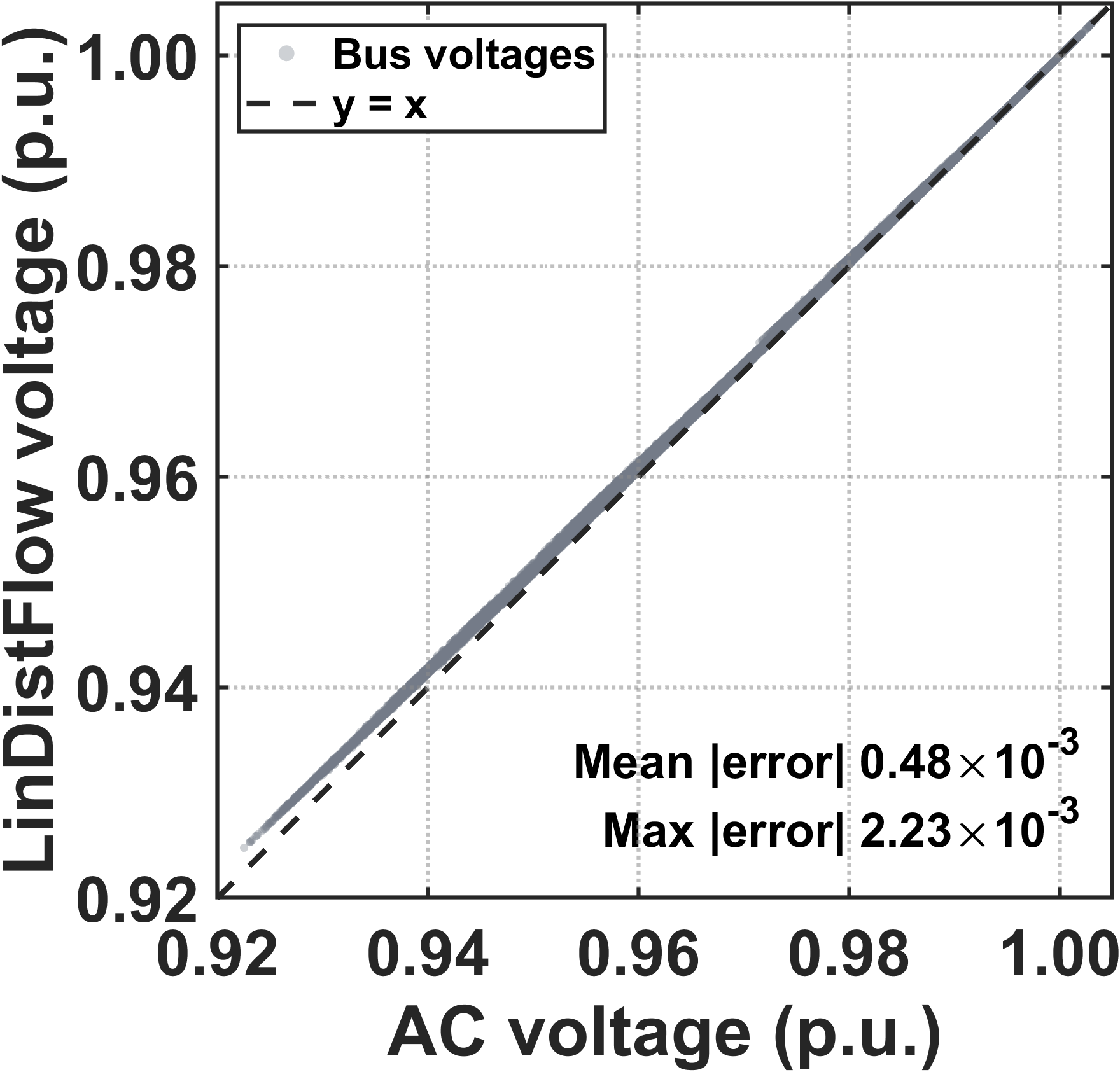}
    \caption{Comparison between linearized distribution power flow and nonlinear AC bus voltages across 1,000 random operating states.}
    \label{fig:voltage_accuracy}
\end{figure}

Fig.~\ref{fig:repair_dist} and Fig.~\ref{fig:voltage_accuracy} confirm the fidelity of our physical environment models. As shown in Fig.~\ref{fig:repair_dist}, the fitted lognormal curve closely matches the empirical histogram of 1.73 million EAGLE I outage events, accurately capturing both rapid early reclosures and long tail persistent outages exceeding the $120\text{ min}$ horizon. As shown in Fig.~\ref{fig:voltage_accuracy}, linearized distribution power flow voltages align tightly along the $y = x$ identity line against nonlinear AC power flow solutions from pandapower across 1,000 random operating states totaling 29,629 bus samples. The mean absolute voltage deviation is only $0.48 \times 10^{-3}\text{ p.u.}$ and the maximum deviation is $2.23 \times 10^{-3}\text{ p.u.}$, verifying that our physics grounded evaluation enforces accurate network voltage constraints while maintaining fast MILP tractability.

The recurrent state space world model contains 5.8 million parameters, combining a gated recurrent unit deterministic state with 16 discrete categorical latent variables of 16 classes each. It is trained for 40,000 gradient steps with batch size 128 on 200,000 offline trajectories spanning 4.8 million decision steps. Shuffling the 24 vehicle feature slots during training enables a single trained model to generalize seamlessly across fleets of $6$ to $24$ vehicles. During online execution, the planner samples $K = 8$ belief particles, retains the top $N^{\text{top}} = 6$ candidates after lightweight pre screening, and solves all deterministic MILP subproblems in parallel across multi core processors using the HiGHS solver.

\subsection{Baselines and Main Restoration Performance}

To rigorously evaluate the proposed physics grounded world model planner, we compare it against five deployable baselines and a full information oracle bound. The first baseline is a greedy priority rule that dispatches vehicles to the nearest reachable critical loads ranked by priority weight $w_i$ based on the latest received telemetry. The second baseline is stale telemetry MILP, which treats the most recent lossy and delayed measurements as the current ground truth state and solves the deterministic restoration MILP in a rolling manner. The third baseline is GRU filter and MILP, where a recurrent neural network trained with supervised hidden state labels reconstructs the grid and road states before solving the rolling MILP. The fourth baseline is GRU filter and EV MILP, which pairs the same supervised recurrent state filter with the exact expected value anchor formulation of our planner to establish a strict like for like comparison. The fifth baseline is recurrent MAPPO, which trains a shared recurrent actor and a centralized critic with privileged training state access end to end over the exact same total offline and online interaction budget as the world model. Finally, the full information oracle solves the rolling MILP with zero delay, zero drop access to all true branch faults, repair completion steps, and road states, establishing the theoretical performance lower bound.

All learned methods are trained and evaluated across five independent random seeds, while deterministic rule and optimization baselines execute single deterministic runs. Every method receives an equal hyperparameter tuning budget strictly on the 200 validation scenarios before single pass blind evaluation on the 500 standard test scenarios and 200 extreme shift scenarios. We report mean wENS, worst 10 percent tail scenario mean wENS, time to first critical load supply, area under the restoration curve denoted by AUC, paired differences against our planner with 95 percent bootstrap confidence intervals, and pairwise scenario win rates.

\begin{table*}[!t]
\centering
\caption{Restoration Performance Comparison on System 1 Across 500 Standard Test Scenarios and 200 Extreme Shift Scenarios}
\label{tab:system1_main}
\footnotesize
\setlength{\tabcolsep}{4pt}
\renewcommand{\arraystretch}{1.2}
\begin{tabular*}{\textwidth}{@{\extracolsep{\fill}}lcccccccc@{}}
\toprule
 & & \multicolumn{6}{c}{Test} & \multicolumn{1}{c}{Shift} \\
\cmidrule(lr){3-8} \cmidrule(l){9-9}
Method & Seeds & wENS (kWh) & Worst 10\% & First (min) & AUC & $\Delta$ wENS [95\% CI] & Win & wENS (kWh) \\
\midrule
Greedy priority rule & 1 & 436.1 [410.1, 462.9] & 1058.2 & 15.7 & 0.563 & $-128.0$ [$-140.7$, $-115.4$] & 85.5\% & 431.0 [391.3, 472.1] \\
Stale telemetry MILP & 1 & 361.0 [337.1, 385.5] & 985.8 & 13.5 & 0.639 & $-52.9$ [$-59.7$, $-46.2$] & 82.3\% & 393.9 [353.7, 434.5] \\
GRU filter and MILP & 5 & 351.4 [328.1, 375.3] & 958.4 & 13.8 & 0.646 & $-43.3$ [$-49.2$, $-37.4$] & 81.6\% & 384.2 [346.4, 424.5] \\
GRU filter and EV MILP & 5 & 341.7 [318.6, 365.5] & 957.5 & 13.2 & 0.655 & $-33.6$ [$-38.2$, $-29.2$] & 81.0\% & ——  \\
Recurrent MAPPO & 5 & 380.3 [356.3, 404.9] & 1003.8 & 23.1 & 0.595 & $-72.2$ [$-82.1$, $-62.4$] & 80.6\% & 392.6 [358.5, 430.8] \\
\midrule
\textbf{Proposed planner} & \textbf{5} & \textbf{308.1 [285.5, 331.1]} & \textbf{923.7} & \textbf{12.9} & \textbf{0.689} & \textbf{Reference} & \textbf{Ref.} & \textbf{331.0 [294.8, 369.3]} \\
\midrule
Full information oracle & 1 & 265.8 [245.0, 287.3] & 865.7 & 12.0 & 0.731 & $+42.3$ [$+35.1$, $+49.9$] & 19.9\% & 274.7 [243.4, 309.7] \\
\bottomrule
\end{tabular*}
\par\vspace{5pt}
\noindent\begin{minipage}{\textwidth}
\footnotesize
Lower wENS and faster first supply indicate superior restoration performance, whereas higher AUC indicates sustained critical load coverage. Paired difference $\Delta$ equals proposed planner wENS minus row method wENS on matched test scenarios, so negative values confirm superior performance by our planner.
\end{minipage}
\end{table*}

Table~\ref{tab:system1_main} summarizes the quantitative restoration results on System 1. Across the 500 standard test scenarios, our planner achieves the lowest deployable mean wENS of $308.1\text{ kWh}$, reducing unserved weighted energy by $52.9\text{ kWh}$ or $14.7\%$ relative to stale telemetry MILP at $361.0\text{ kWh}$, by $43.3\text{ kWh}$ or $12.3\%$ relative to GRU filter and MILP at $351.4\text{ kWh}$, by $33.6\text{ kWh}$ or $9.8\%$ relative to the like for like GRU filter and EV MILP baseline at $341.7\text{ kWh}$, by $72.2\text{ kWh}$ or $19.0\%$ relative to recurrent MAPPO at $380.3\text{ kWh}$, and by $128.0\text{ kWh}$ or $29.3\%$ relative to the greedy priority rule at $436.1\text{ kWh}$. Every paired 95 percent bootstrap confidence interval strictly excludes zero, confirming high statistical significance, and our planner directly outperforms each deployable baseline in $80.6\%$ to $85.5\%$ of matched scenarios. Relative to the information gap between stale telemetry MILP at $361.0\text{ kWh}$ and the full information oracle at $265.8\text{ kWh}$, our planner closes $55.6\%$ of the gap, whereas supervised GRU filtering closes only $10.1\%$ and recurrent MAPPO widens the gap.

Our planner also delivers the strongest tail resilience and fastest emergency response among all deployable methods. It lowers the worst 10 percent tail mean wENS to $923.7\text{ kWh}$, saving $62.1\text{ kWh}$ over stale telemetry MILP and $33.8\text{ kWh}$ over GRU filter and EV MILP, while achieving the shortest time to first supply at $12.9\text{ min}$ and the highest restoration AUC at $0.689$. Under the 200 extreme shift scenarios combining contiguous road closures with packet drop rates of $0.7$ to $0.8$, our planner maintains superior generalization with a mean wENS of $331.0\text{ kWh}$, outperforming stale telemetry MILP at $393.9\text{ kWh}$ by $62.9\text{ kWh}$ or $16.0\%$, outperforming GRU filter and MILP at $384.2\text{ kWh}$ by $53.2\text{ kWh}$, and closing $52.8\%$ of the shifted information gap.

\begin{figure}[t]
\centering
\includegraphics[width=0.80\columnwidth]{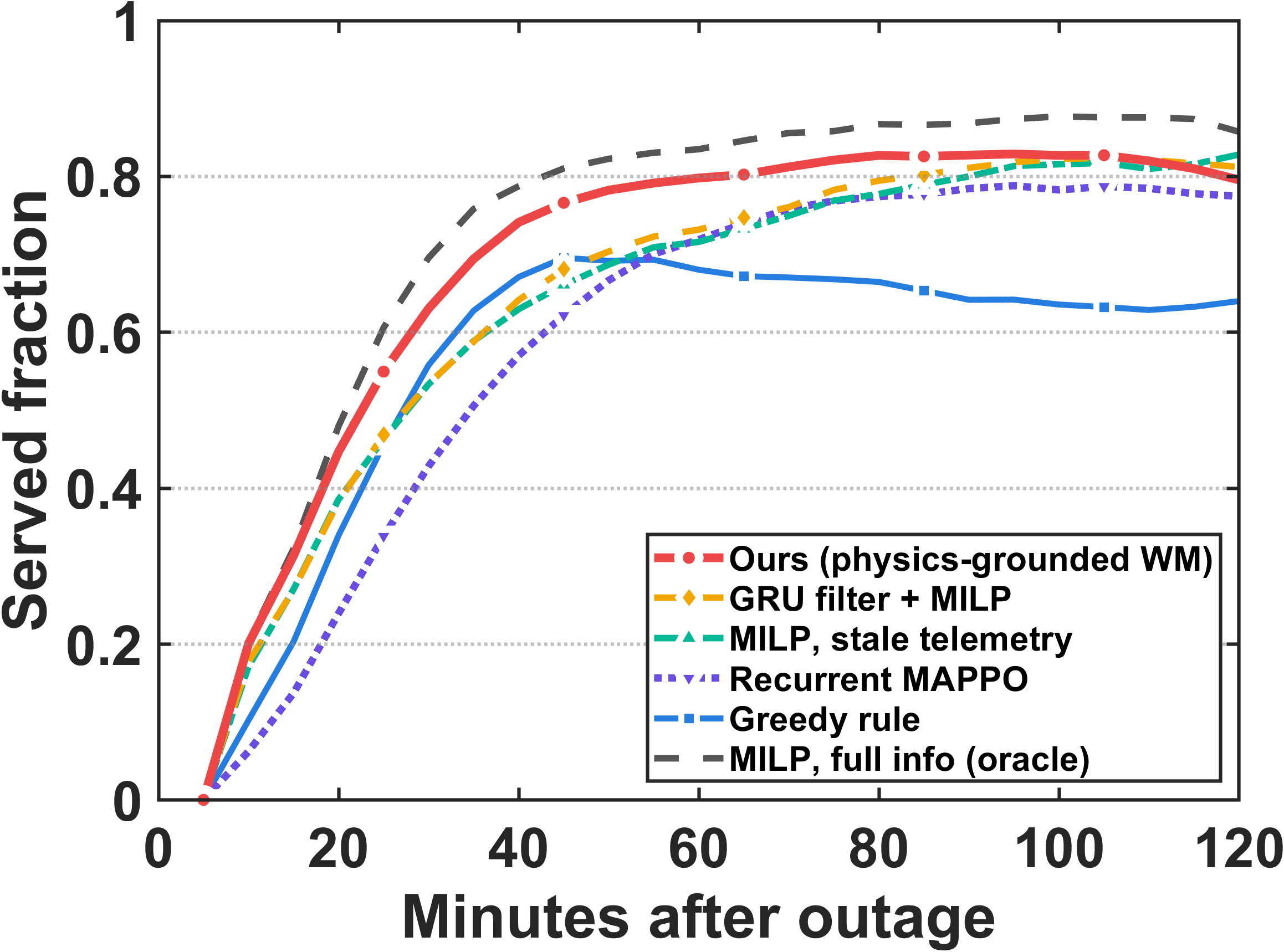}\\[2pt]
{\small (a)}\\[6pt]
\includegraphics[width=0.80\columnwidth]{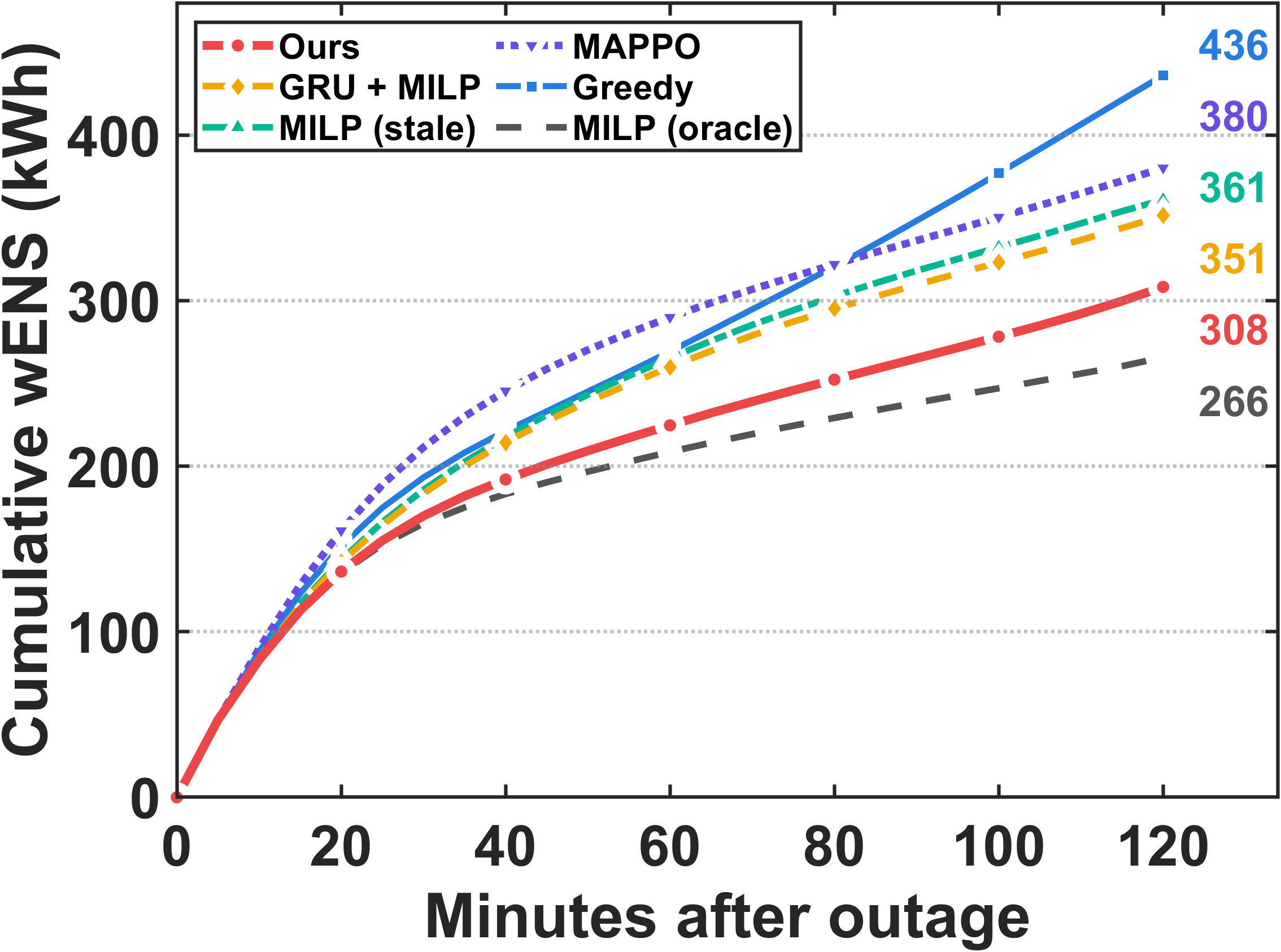}\\[2pt]
{\small (b)}
\caption{Dynamic restoration trajectories on the System 1 test set. (a) Unweighted critical load served fraction. (b) Cumulative wENS across the 120 minute horizon.}
\label{fig:system1_trajectories}
\end{figure}

Fig.~\ref{fig:system1_trajectories} illustrates the step by step restoration trajectories averaged over the 500 test scenarios. As shown in Fig.~\ref{fig:system1_trajectories}(a), once initial vehicles traverse darkened intersections and connect to grid access points around $15$ to $20\text{ min}$ after outage onset, our planner establishes a decisive lead in critical load served fraction over all deployable baselines. Its served fraction climbs rapidly to $0.78$ by minute $45$ and remains above $0.82$ through minute $80$, closely tracking the full information oracle throughout the critical early and middle restoration window. Although several baselines gradually approach a similar served fraction near minute $120$ as natural feeder repairs accumulate, unserved energy accrues irreversibly over time, locking in the early service advantage. As shown in Fig.~\ref{fig:system1_trajectories}(b), cumulative wENS curves separate distinctly after minute $20$, and our planner maintains the lowest cumulative unserved energy at every single decision step, converging to $308\text{ kWh}$ in exact agreement with Table~\ref{tab:system1_main}. By contrast, recurrent MAPPO suffers slow early ramp up under partial observability, while the greedy priority rule depletes vehicle batteries prematurely after minute $50$ and incurs steep late horizon energy losses.

\subsection{Spatiotemporal Case Study, Fleet Scalability, and Online Runtime}

\begin{figure*}[t]
    \centering
    \includegraphics[width=0.95\textwidth]{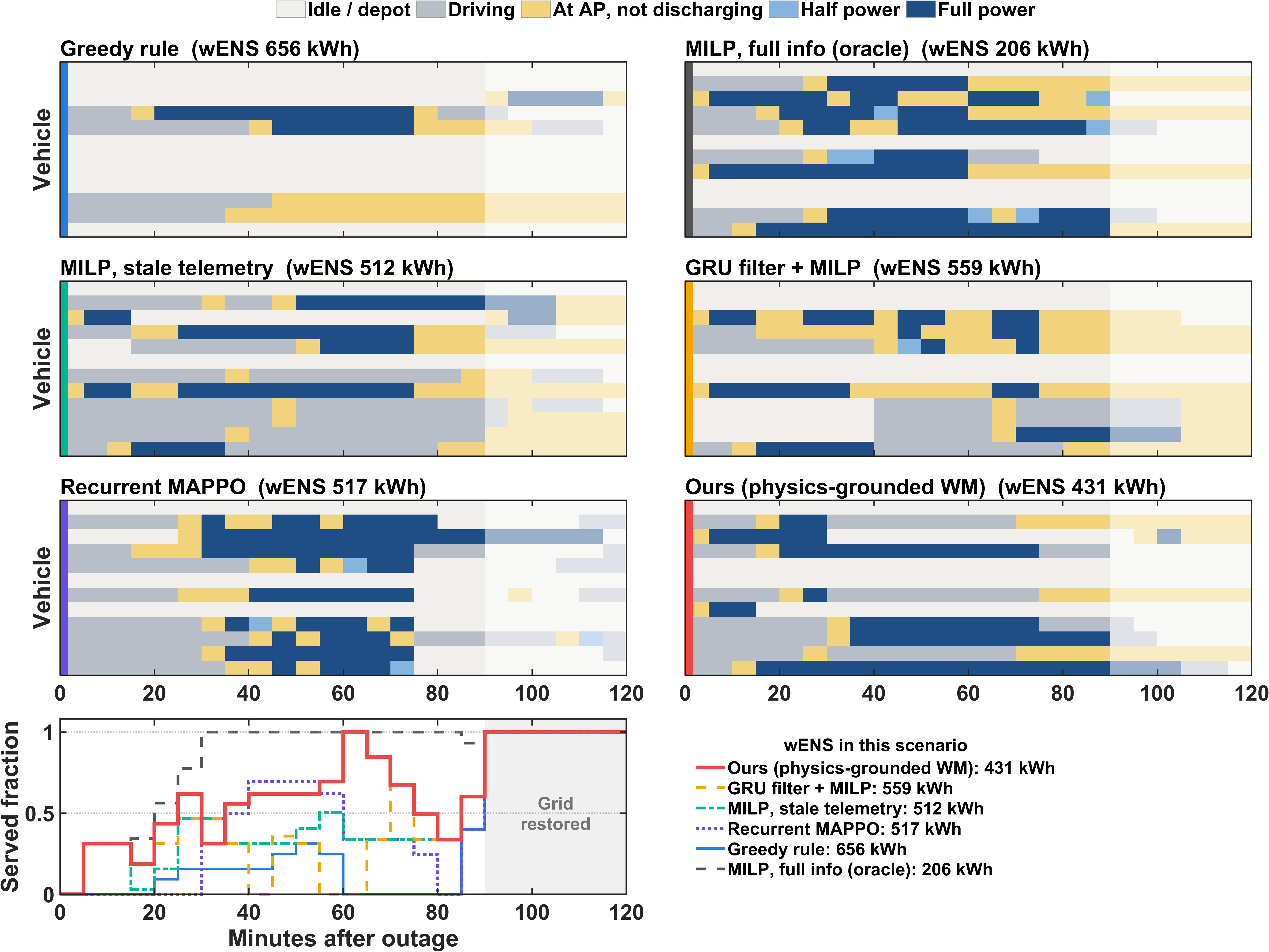}
    \caption{Detailed vehicle activity schedules and critical load served fraction in a representative multi fault test scenario with grid restoration at minute 90.}
    \label{fig:case_study}
\end{figure*}

To examine the microscopic decision behavior of our planner under coupled communication loss and road congestion, Fig.~\ref{fig:case_study} presents vehicle activity schedules in the top six panels and critical load served trajectories in the bottom panel for a representative multi fault test scenario where grid restoration occurs at minute 90. In this challenging scenario, stale telemetry MILP repeatedly reroutes vehicles based on outdated fault and road reports, spending $107$ vehicle steps driving while delivering only $150\text{ kWh}$ to critical loads. Consequently, its mean served fraction over the first $90\text{ min}$ reaches only $0.33$, resulting in a scenario wENS of $512\text{ kWh}$. Similarly, GRU filter and MILP at $559\text{ kWh}$, recurrent MAPPO at $517\text{ kWh}$, and the greedy priority rule at $656\text{ kWh}$ suffer from unproductive transit or idle waiting at access points, leaving critical loads severely under supplied.

By contrast, our planner infers congested corridors caused by darkened traffic signals and ODD restrictions through its world model belief particles and commits vehicles decisively to high value access points via multi particle physics scoring and trust region filtering. As shown in Fig.~\ref{fig:case_study}, our fleet reduces unproductive driving time by $39.3\%$ to only $65$ vehicle steps and increases delivered energy by $31.3\%$ to $197\text{ kWh}$. Over the initial $90\text{ min}$ outage window, our planner raises the mean critical load served fraction from $0.33$ to $0.51$, restoring approximately $60\%$ of critical demand near minute $40$ and achieving full $100\%$ critical load service at minute $60$. Our planner lowers the scenario wENS to $431\text{ kWh}$, outperforming stale telemetry MILP by $81\text{ kWh}$, recurrent MAPPO by $86\text{ kWh}$, GRU filter and MILP by $128\text{ kWh}$, and the greedy priority rule by $225\text{ kWh}$. Across five independent random seeds of the planner on this scenario, the realized wENS spans $288$ to $503\text{ kWh}$, consistently beating every deterministic deployable baseline ranging from $512$ to $656\text{ kWh}$.

Because the world model shuffles the 24 vehicle feature slots during offline training, a single trained model scales directly to fleets of varying sizes without any retraining or parameter retuning. When evaluated on the System 1 test set with fleet sizes of $6$, $12$, and $24$ vehicles, our planner achieves the lowest deployable mean wENS across every scale at $478.3\text{ kWh}$, $308.1\text{ kWh}$, and $212.6\text{ kWh}$, outperforming the strongest deployable baseline at each respective scale, which reaches $507.8\text{ kWh}$, $351.4\text{ kWh}$, and $261.9\text{ kWh}$. At the largest scale of $24$ vehicles, where multi vehicle coordination across spatially distributed access points becomes substantially more complex, our planner saves $49.3\text{ kWh}$ or $18.8\%$ relative to the best deployable baseline, demonstrating strong spatial coordination scalability.

We further verify the real time computational efficiency of our planner on a 20 core parallel processor platform. Across fleet sizes of $6$, $12$, and $24$ vehicles, the average single step wall clock runtime encompassing world model belief inference, lightweight candidate pre screening, and parallel MILP value evaluation is only $287\text{ ms}$, $382\text{ ms}$, and $417\text{ ms}$, respectively. Even for the largest $24$ vehicle fleet, the 95th percentile runtime remains just $1.4\text{ s}$. This execution latency accounts for less than $0.14\%$ of the $\Delta t = 5\text{ min}$ or $300\text{ s}$ dispatch interval, operating more than $700$ times faster than real time control requirements and confirming seamless online deployability.

\section{Sensitivity, Coupling, and Diagnostic Analyses}

This section investigates the robustness, physical coupling mechanisms, and internal decision fidelity of the proposed world model planner. We first evaluate sensitivity across varying packet drop rates and communication delays. We then isolate the effects of autonomous vehicle operating limits and darkened traffic signals through a six regime coupling ablation. Finally, we diagnose candidate ranking accuracy and demonstrate zero shot cross network transfer to a larger coupled power and road system.

\subsection{Sensitivity to Degraded Telemetry}

\begin{figure}[t]
\centering
\includegraphics[width=0.8\columnwidth]{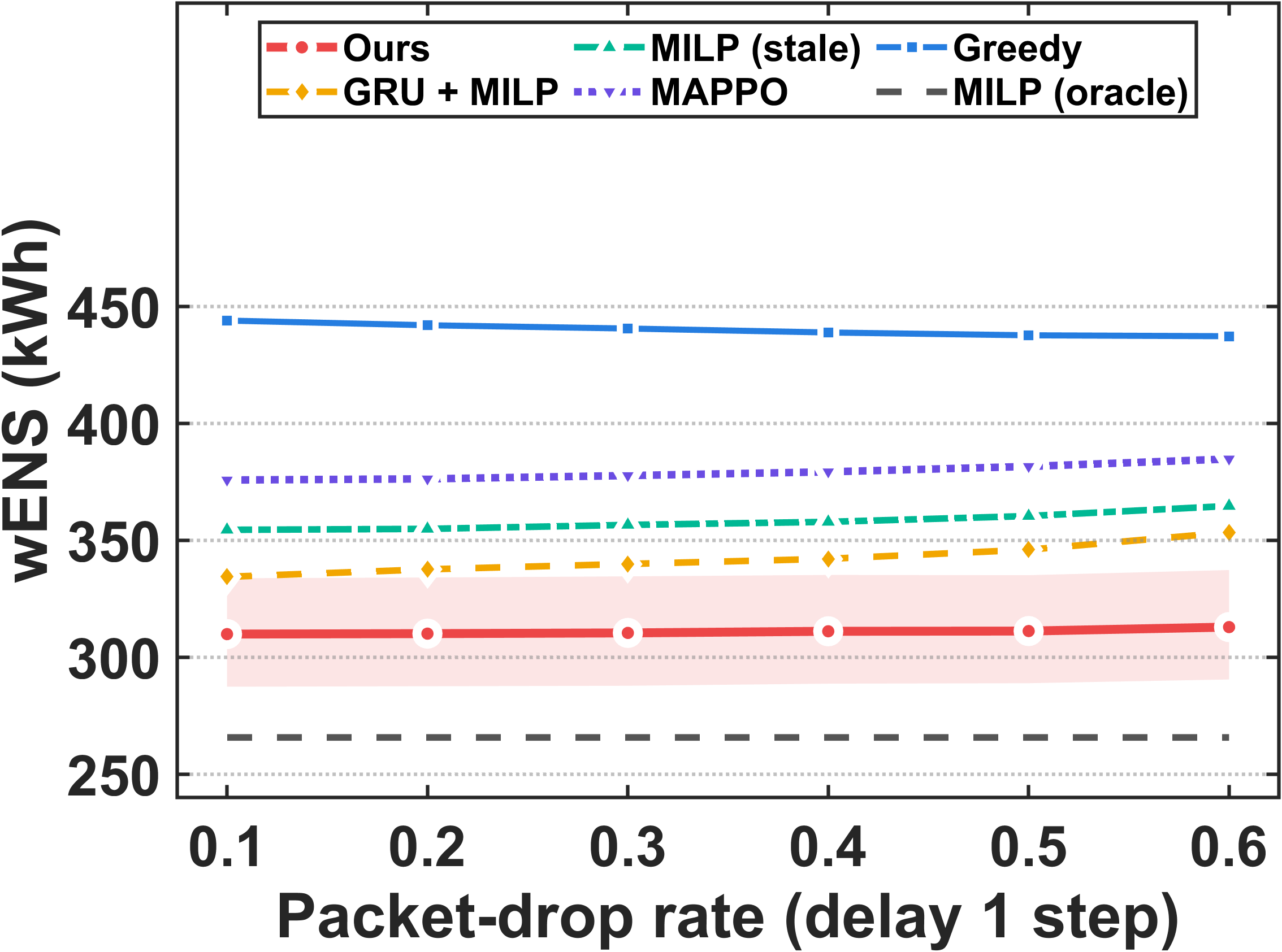}\\[2pt]
{\small (a)}\\[6pt]
\includegraphics[width=0.8\columnwidth]{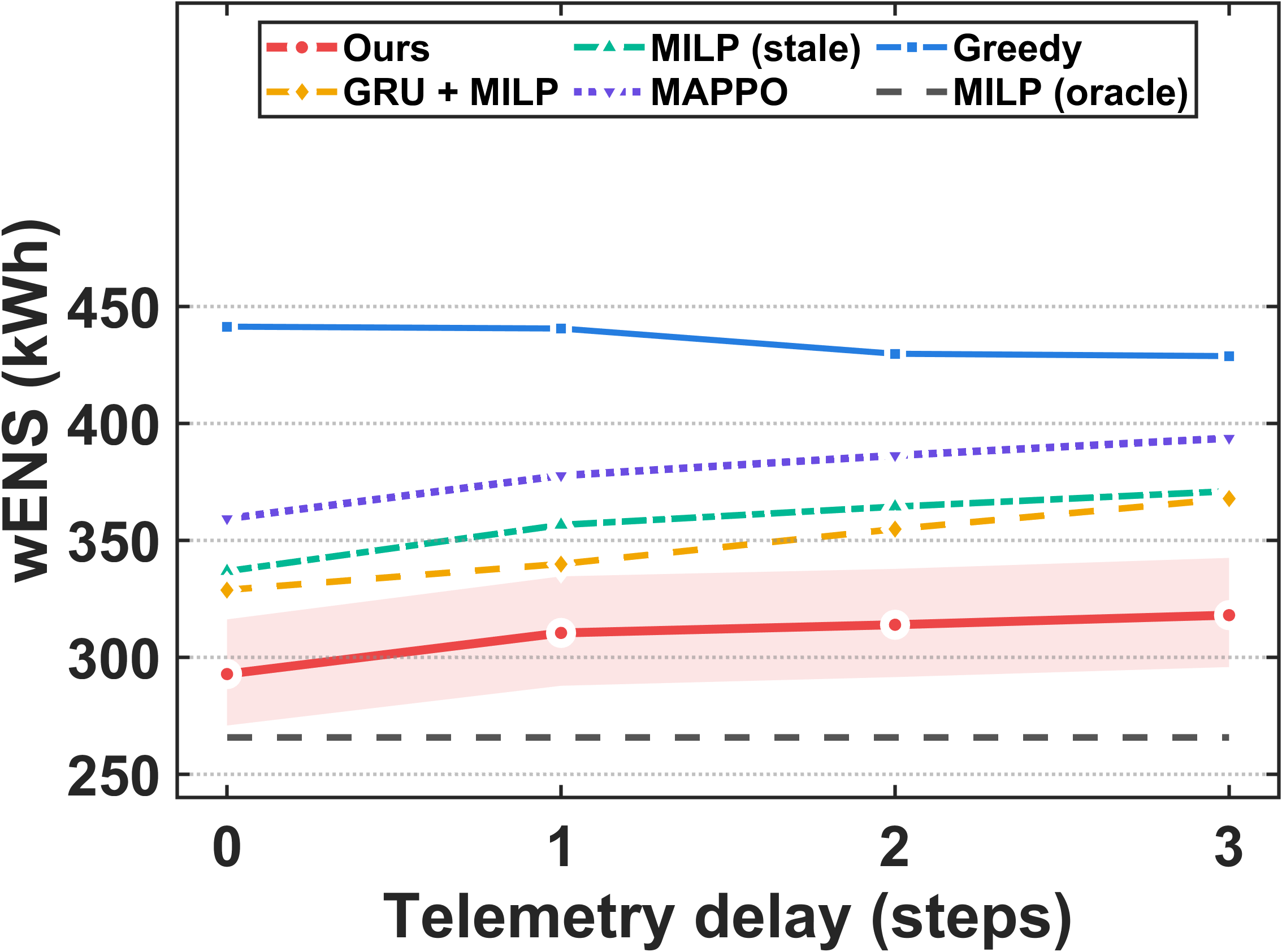}\\[2pt]
{\small (b)}
\caption{Sensitivity analysis on System 1. (a) Mean wENS across packet drop rates. (b) Mean wENS across telemetry delays.}
\label{fig:telemetry_sensitivity}
\end{figure}

To examine decision robustness under progressive communication degradation, Fig.~\ref{fig:telemetry_sensitivity} presents mean wENS across packet drop rates and asynchronous telemetry delays on the System 1 test set. In the top panel of Fig.~\ref{fig:telemetry_sensitivity}, the communication delay is fixed at one step while the packet drop rate increases from $0.1$ to $0.6$. Under rising packet loss, the mean wENS of GRU filter and MILP climbs steadily from $335\text{ kWh}$ to $354\text{ kWh}$, stale telemetry MILP degrades from $355\text{ kWh}$ to $365\text{ kWh}$, and recurrent MAPPO rises from $376\text{ kWh}$ to $385\text{ kWh}$. By contrast, our planner maintains a remarkably flat trajectory across the entire packet drop spectrum, holding mean wENS between $310\text{ kWh}$ and $313\text{ kWh}$ by propagating discrete latent belief particles through the recurrent state space world model.

In the bottom panel of Fig.~\ref{fig:telemetry_sensitivity}, asynchronous telemetry delay varies from $0$ steps to $3$ steps, corresponding to up to $15\text{ min}$ of measurement staleness. Increasing latency causes severe performance deterioration for conventional methods, pushing GRU filter and MILP upward by $39\text{ kWh}$ from $329\text{ kWh}$ to $368\text{ kWh}$, stale telemetry MILP from $337\text{ kWh}$ to $372\text{ kWh}$, and recurrent MAPPO from $359\text{ kWh}$ to $394\text{ kWh}$. Our planner achieves $293\text{ kWh}$ under zero delay and keeps mean wENS strictly below $318\text{ kWh}$ even at the maximum $3$ step delay, confirming strong temporal state tracking and multi particle planning resilience.

\subsection{Autonomous Vehicle and Grid Coupling Ablation}

\begin{figure*}[t]
    \centering
    \includegraphics[width=0.9\textwidth]{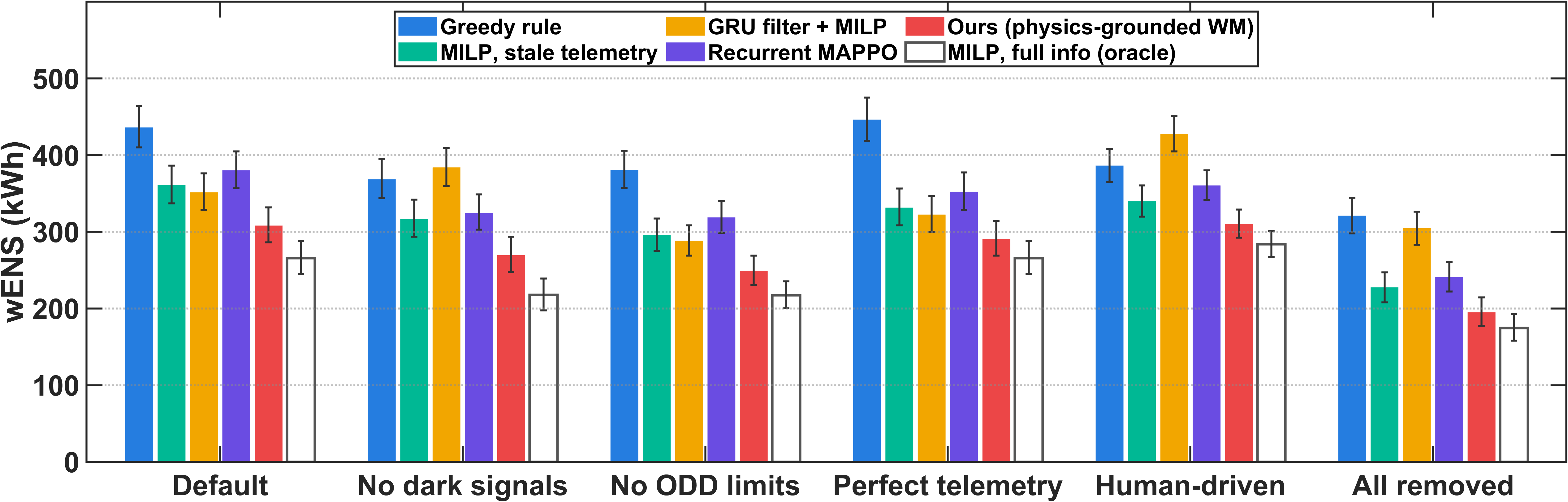}
    \caption{Ablation of autonomous vehicle operating constraints and telemetry degradation across six coupled operating regimes on System 1.}
    \label{fig:av_coupling}
\end{figure*}

To isolate the individual and combined impacts of autonomous vehicle mobility constraints and lossy telemetry, Fig.~\ref{fig:av_coupling} evaluates all methods across six coupled operating regimes on System 1. The six regimes comprise the default coupled environment, removal of darkened traffic signal delays, removal of operational design domain road limits, perfect zero drop zero delay telemetry, human driven vehicle operation, and simultaneous removal of all coupling constraints. Across every single regime, our physics grounded world model planner achieves the lowest deployable mean wENS, reaching $308\text{ kWh}$ under the default setting, $269\text{ kWh}$ without darkened signals, $249\text{ kWh}$ without ODD limits, $291\text{ kWh}$ under perfect telemetry, $310\text{ kWh}$ under human driven dispatch, and $195\text{ kWh}$ when all coupling constraints are removed.

The ablation results reveal how tightly coupled road and grid physics shape emergency restoration performance. Removing darkened signal delays reduces our mean wENS by $39\text{ kWh}$ from $308\text{ kWh}$ to $269\text{ kWh}$, whereas removing ODD road closures reduces our mean wENS by $59\text{ kWh}$ to $249\text{ kWh}$. Conventional baselines that ignore these coupled road impedances suffer severe congestion and access point starvation, as seen in GRU filter and MILP degrading to $384\text{ kWh}$ when darkened signals are removed and $428\text{ kWh}$ under human driven operation due to distribution shift. By jointly encoding vehicle locations, battery energy, feeder de energization, and road traversal delays inside the world model latent state, our planner proactively reroutes around blocked corridors and maintains consistent superiority across all operational regimes.

Even when perfect telemetry eliminates all packet drops and communication delays, stochastic repair completion times and future road dynamics remain unobserved. Under perfect telemetry, our planner achieves $291\text{ kWh}$ and outperforms stale telemetry MILP at $332\text{ kWh}$ by $41\text{ kWh}$ and GRU filter and MILP at $322\text{ kWh}$ by $31\text{ kWh}$. When all coupling and telemetry constraints are removed in the rightmost regime, our planner further lowers mean wENS to $195\text{ kWh}$ compared with $228\text{ kWh}$ for stale telemetry MILP and $304\text{ kWh}$ for GRU filter and MILP, confirming that multi particle lookahead optimization delivers substantial gains across both constrained and idealized environments.

\subsection{Candidate Scoring Diagnostics and Cross Network Transfer}

\begin{figure*}[t]
    \centering
    \begin{minipage}[b]{0.32\textwidth}
        \centering
        \includegraphics[width=\linewidth]{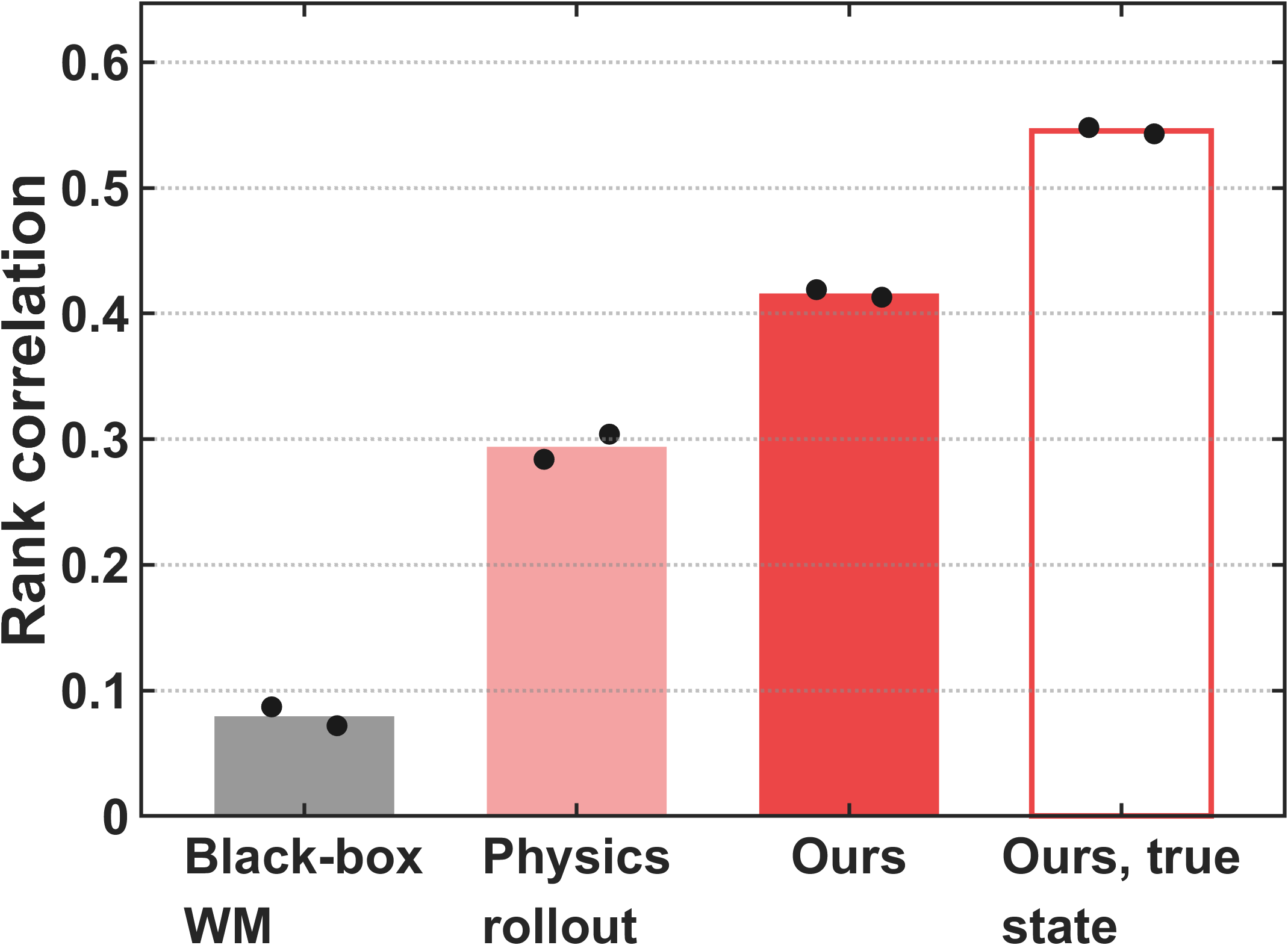}\\[3pt]
        {\small (a)}
    \end{minipage}\hfill
    \begin{minipage}[b]{0.32\textwidth}
        \centering
        \includegraphics[width=\linewidth]{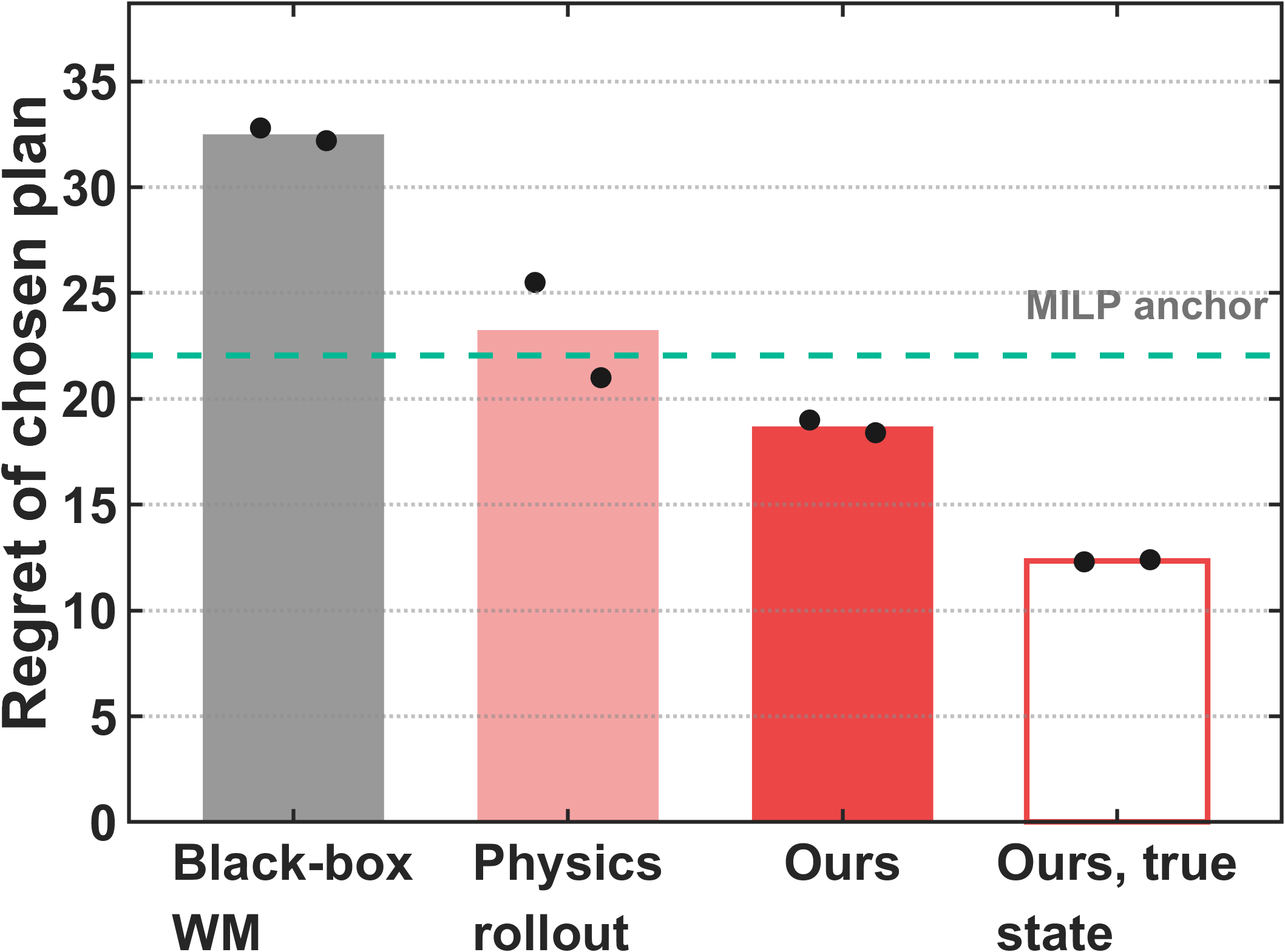}\\[3pt]
        {\small (b)}
    \end{minipage}\hfill
    \begin{minipage}[b]{0.32\textwidth}
        \centering
        \includegraphics[width=\linewidth]{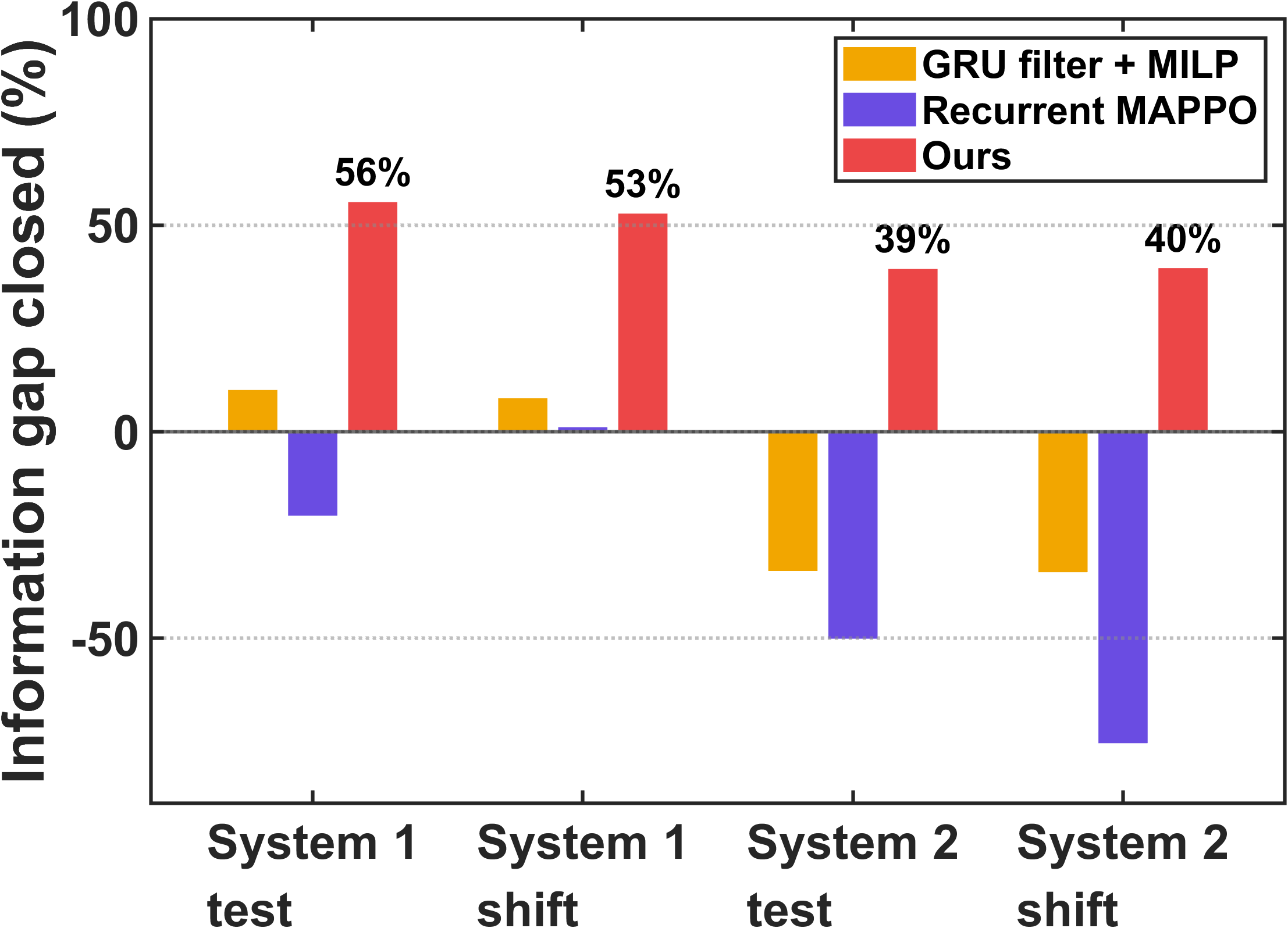}\\[3pt]
        {\small (c)}
    \end{minipage}
    \caption{Diagnostic evaluation of (a) candidate ranking correlation, (b) selected plan regret, and (c) information gap closure across System 1 and System 2 regimes.}
    \label{fig:ranking_transfer}
\end{figure*}

To verify the necessity of our two stage candidate evaluation architecture, Fig.~\ref{fig:ranking_transfer} diagnoses scoring fidelity and cross network generalization. As shown in Fig.~\ref{fig:ranking_transfer}a, we measure the rank correlation between predicted candidate scores and true oracle restoration returns across the candidate pool. Purely data driven black box world model rollouts achieve a rank correlation of only $0.08$ because multi step distribution power flow and vehicle energy coupling are difficult to approximate without explicit physics. Simplified physics rollouts improve rank correlation to $0.295$, whereas our parallel MILP physics scorer operating over recurrent world model belief particles raises rank correlation to $0.415$, representing a $5.2$ fold improvement over the black box world model and approaching the $0.545$ upper bound obtained under true state access.

As illustrated in Fig.~\ref{fig:ranking_transfer}b, decision regret is evaluated for each selected plan relative to the best candidate in the pool, benchmarked against direct execution of the expected value MILP anchor shown by the horizontal dashed line at $22.0\text{ kWh}$. Both black box world model scoring at $32.5\text{ kWh}$ and simplified physics rollouts at $23.2\text{ kWh}$ incur higher regret than the expected value MILP anchor alone. By evaluating candidate schedules with exact linearized power flow across diverse latent belief particles, our planner lowers decision regret to $18.7\text{ kWh}$, surpassing the single point MILP anchor and moving substantially toward the $12.5\text{ kWh}$ true state reference.

In Fig.~\ref{fig:ranking_transfer}c, we summarize the percentage of the information gap closed between stale telemetry MILP and the full information oracle across four test regimes, including zero shot transfer to System 2 without any model retraining or hyperparameter retuning. On System 1, our planner closes $56\%$ of the information gap on the standard test set and $53\%$ on the extreme shift set, corresponding to the exact $55.6\%$ and $52.8\%$ reductions reported earlier. When deployed zero shot onto System 2 coupling the IEEE 69 bus feeder with the 74 intersection and 258 link Eastern Massachusetts road network, supervised GRU filter and MILP widens the information gap by $33\%$ on both test and shift sets, while recurrent MAPPO widens the gap by $50\%$ on the test set and $75\%$ on the shift set due to unseen network topology. Conversely, our physics grounded world model planner transfers seamlessly to the larger unseen topology, closing $39\%$ of the information gap on the System 2 test set and $40\%$ on the System 2 extreme shift set.

\section{Conclusion}\label{sec:conclusion}

This paper presents a physics grounded world model planning framework for coordinating autonomous mobile energy storage fleets in post outage distribution network restoration under partial observability, lossy asynchronous telemetry, and coupled road and power constraints. By integrating recurrent state space belief inference with lightweight candidate pre screening, parallel mixed integer linear programming physics scoring, and belief uncertainty trust region filtering, the planner achieves the lowest deployable mean weighted energy not served at $308.1\text{ kWh}$ across 500 standard test scenarios on the coupled IEEE 33 bus and Sioux Falls system, reducing unserved weighted energy by $14.7\%$ to $29.3\%$ relative to deployable baselines, outperforming them in $80.6\%$ to $85.5\%$ of matched scenarios, and closing $55.6\%$ of the information gap toward the full information oracle. Furthermore, the proposed framework maintains superior performance at $331.0\text{ kWh}$ under extreme distribution shifts, transfers zero shot to the larger coupled IEEE 69 bus and Eastern Massachusetts network with $39\%$ to $40\%$ information gap closure, scales seamlessly across fleets of $6$ to $24$ vehicles without retraining, and executes in $287$ to $417\text{ ms}$ per step, providing a practical real time decision tool for resilient distribution grid restoration.

\end{document}